\documentclass[twocolumn,prb,aps,preprintnumbers,showkeys,superscriptaddress]{revtex4-2}

\usepackage{tikz}
\usetikzlibrary{decorations.pathmorphing, arrows.meta, decorations.markings, positioning, calc}
\usepackage{graphicx}
\usepackage{amsmath}
\usepackage{inputenc}
\usepackage{mathtools}
\usepackage{amssymb}
\usepackage{braket}
\usepackage{setspace}
\usepackage{makeidx}
\usepackage{bm}
\usepackage{color}
\usepackage{natbib}
\usepackage{placeins}
\usepackage{mathrsfs}
\usepackage{comment}

\begin{document}
	\title{Parametric control of steady-state quantum correlations in a non-Hermitian cavity dimer} 
	\author{Faisal Farooq}
	\affiliation{Quantum Dynamics Lab, Department of Physics, University of Kashmir, Srinagar-190006, India}
	
	\author{Muzaffar Qadir Lone}
	\email{lone.muzaffar@uok.edu.in}
	\affiliation{Quantum Dynamics Lab, Department of Physics, University of Kashmir, Srinagar-190006, India}
	\begin{abstract}

		We investigate  the steady-state dynamics of two coupled cavities with balanced gain and loss in the presence of parametric driving using the Schwinger–Keldysh functional formalism. This approach allows us to analyze the non-Hermitian dynamics and evaluate steady-state observables associated with non-classical behavior. We show that a parametric drive breaks the exact $\mathcal{PT}$ symmetry of the system and acts as a control parameter that induces a population imbalance between the cavities.   The interplay of coherent tunneling, balanced loss-gain and two photon driving give rise to pronounced population imbalance between the cavities that tends to a limiting value for strong dissipation. This signals a drive-induced localization and Zeno-like suppression of photon distribution. Intermode quantum correlations are characterized using the entanglement negativity, revealing a drive-dependent threshold for entanglement generation and the occurrence of entanglement sudden death at finite dissipation.
		In addition, near the exceptional points  the  system becomes sensitive to fluctuations resulting in the minimum of the steady state purity. The presence of the parametric drive modifies this behavior by lifting the non-Hermitian spectral degeneracy and altering the steady-state coherence properties of the system.  Our results demonstrate how parametric driving provides a versatile mechanism for controlling localization, quantum correlations, and fluctuation properties in driven-dissipative non-Hermitian systems.
		
	\end{abstract}
	
	\maketitle
	
\section{Introduction}
\label{Sec1}

The generation and control of quantum correlations \cite{rahman2023extremal} like entanglement \cite{forbes2025heralded} form central themes in open quantum systems \cite{von,hp,rivas}. The dissipation-driven quantum systems like photonic \cite{deng2026dissipation,miguel2025photon} and optomechanical \cite{bibak2023dissipative} platforms provide versatile settings where complex interplay between coherent interactions and Lindblad dynamics \cite{hp,rivas,barontini,weiss} enable a realization of non-equilibrium steady states with no classical counter part \cite{mandel1986non,kwon2019nonclassicality}. 
In these systems, the external drive can generate entanglement \cite{ye2022speedup}, while dissipation introduce fluctuations \cite{fujimoto2022impact} that compete with these correlations.
Understanding how these mechanisms collectively determine the structure of steady states is therefore important, both for fundamental studies of non-equilibrium quantum matter \cite{grass2025colloquium} and for potential applications in quantum technologies \cite{bozzio2022enhancing,zhu2023interactive,yan2021generation}.

Non-Hermitian quantum systems \cite{bender2007making,yamamoto,nakagawa,yamamoto2} have gained significant importance in recent years where the gain and loss play an essential role \cite{huber2020nonequilibrium}. In particular, these systems in presence of balanced loss and gain exhibit parity-time ($\mathcal{PT}$) symmetry \cite{bender1999pt,bender2019pt,bender1998real} that leads to unconventional dynamical behaviour. A hallmark of such systems is the presence of the \textit{exceptional point} (EP) \cite{miri2019exceptional,ozdemir2019parity,el2018non}, where both eigenvalues and eigenvectors of the dynamical generator coalesce. Exceptional points have been widely studied in optical resonators\cite{takata2022imaginary}, photonic lattices \cite{regensburger2012parity,muniz20192d}, and cavity-QED systems \cite{lee2024frequency}, where they lead to phenomena such as enhanced sensitivity \cite{yang2023spectral,cui2023enhancing}, mode hybridization \cite{ramezanpour2025exceptional}, and nontrivial dynamical responses \cite{hashemi2022linear}.

A particularly interesting regime arises in the vicinity of exceptional points, where the dynamical modes of the system become nearly degenerate and the response to fluctuations is strongly enhanced \cite{mao2024exceptional}. In this regime, even small noise contributions can significantly influence the structure of the steady state. Understanding how quantum correlations behave near such non-Hermitian critical points is therefore an important problem for both fundamental and applied research.

In this work, we investigate the steady-state quantum correlations of a parametrically driven cavity dimer with balanced gain and loss as depicted in  Fig. \ref{fig:cavity_schematic}. The system consists of two coupled cavities connected through coherent photon tunneling, with one cavity subjected to a two-photon parametric drive. Using the Schwinger-Keldysh (SK) field theory \cite{kamenev,torre,sieberer}, we focus on the emergence of non-classical features in the steady state, including signatures of  Zeno-like dynamics {\cite{misra1977zeno, itano1990quantum,ballentine1991comment}, continuous-variable entanglement \cite{adesso2004extremal}, and decoherence \cite{bhattacharyya2023decoherence}.

	Considerable  efforts  \cite{huang2024acoustic,naghiloo2019quantum,guo2009observation, kalozoumis2016pt,cao2022fully,wu2019observation,cao2020reservoir,ashida2020non, chen2021shortcuts,tang2024tunable,huber2020nonequilibrium,qin2018exponentially}  have been devoted to understanding the interplay between balanced gain--loss processes and coherent driving in non-Hermitian systems. These studies have primarily focused on spectral properties \cite{bender1998real}, transport phenomena \cite{hoeller2020non}, sensing applications \cite{cui2023enhancing}, and $\mathcal{PT}$-symmetry-breaking transitions \cite{huber2020emergence,huber2020nonequilibrium}. In contrast, the influence of two-photon parametric driving on nonequilibrium steady-state quantum correlations and entanglement remains largely unexplored. In this work, we demonstrate that the parametric drive fundamentally modifies the spectral structure of the $\mathcal{PT}$-symmetric cavity dimer by completely removing, rather than merely shifting, the exceptional-point (EP) degeneracy. Consequently, the steady-state properties are no longer determined solely by $\mathcal{PT}$-symmetry breaking but instead emerge from the interplay of parametric amplification ($G$), coherent tunneling ($J$), balanced gain--loss processes ($\gamma$), and quantum fluctuations.	

It is  shown that the parametric drive generates squeezing that leads to finite steady-state entanglement between the two cavities, while increasing gain–loss strength progressively suppresses these correlations through noise amplification. At the same time,  \textit{entanglement sudden death} \cite{yu2009sudden}  occurs beyond a critical parameter range, illustrating the fragile nature of nonlocal correlations in non-Hermitian driven-dissipative systems. These findings highlight how  two photon drive can  control the generation and degradation of quantum correlations in cavity dimers.

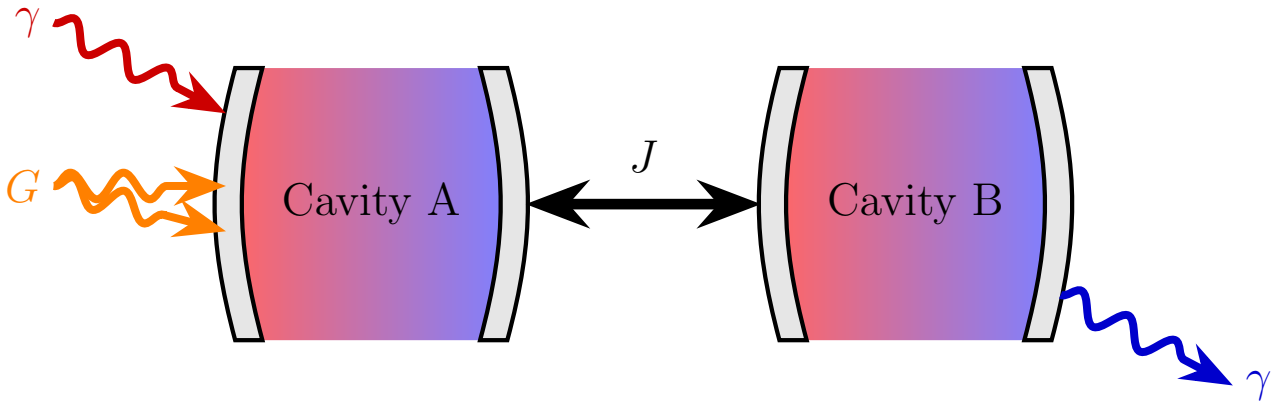
\begin{figure}[t]
	\begin{tikzpicture}[scale=0.6, transform shape]
		
		\tikzset{photon/.style={->, >=Stealth, decorate, decoration={snake, post length=3mm}, line width=1.5pt}}
		
		\begin{scope}[shift={(0,0)}]
			\shade[left color=red!60, right color=blue!50]
			(-1.2, 1.5) to[bend right=15] (-1.2, -1.5) --
			(1.5, -1.5) to[bend left=6] (1.5, 1.5) -- cycle;
			
			\draw[thick, fill=gray!20] (-1.2, 1.5) to[bend right=15] (-1.2, -1.5) -- 
			(-1.5, -1.5) to[bend left=15] (-1.5, 1.5) -- cycle;
			
			\draw[thick, fill=gray!20] (1.2, 1.5) to[bend left=15] (1.2, -1.5) -- 
			(1.5, -1.5) to[bend right=15] (1.5, 1.5) -- cycle;
			
			\node at (0,0) {\Large Cavity A};
		\end{scope}
		
		\begin{scope}[shift={(6,0)}]
			\shade[left color=red!60, right color=blue!50]
			(-1.2, 1.5) to[bend right=15] (-1.2, -1.5) --
			(1.5, -1.5) to[bend left=6] (1.5, 1.5) -- cycle;
			
			\draw[thick, fill=gray!20] (-1.2, 1.5) to[bend right=15] (-1.2, -1.5) -- 
			(-1.5, -1.5) to[bend left=15] (-1.5, 1.5) -- cycle;
			
			\draw[thick, fill=gray!20] (1.2, 1.5) to[bend left=15] (1.2, -1.5) -- 
			(1.5, -1.5) to[bend right=15] (1.5, 1.5) -- cycle;
			
			\node at (0,0) {\Large Cavity B};
		\end{scope}
		
		\draw[<->, >=Stealth, line width=2pt] (1.7, 0) -- (4.3, 0) node[midway, above, yshift=2mm] {\Large $J$};
		
		\draw[photon, red!80!black] (-3.5, 2) -- (-1.6, 1) node[pos=0, left, xshift=0] {\Large $\gamma$};
		
		\draw[photon, orange] (-3.5, 0.2) -- (-1.6, 0.2) node[pos=0, left, xshift=0] {\Large $G$};
		\draw[photon, orange] (-3.5, 0.2) -- (-1.6, -0.3) node[pos=0, left, xshift=0] {};
		
		\draw[photon, blue!80!black] (7.6, -1) -- (9.5, -2) node[pos=1, right, xshift=0] {\Large $\gamma$};
		
	\end{tikzpicture}
	
	\caption{Schematic of the driven-dissipative cavity dimer. Cavity $A$ (left) features linear gain $\gamma$ and two-photon driving $G$, while cavity $B$ (right) experiences linear loss $\gamma$. The inter-cavity coupling strength is $J$.}
	\label{fig:cavity_schematic}
\end{figure}
This paper is organized in the following way. In section \ref{MM}, we introduce model calculations with SK field theory in \ref{SKF}. The spectrum of the model is studied in \ref{SPEC}, the population imbalance in \ref{PIM}. Section \ref{QAZ} discusses Zeno/anti-Zeno-like effects and intermode quantum correlations are taken in \ref{ENT}. Finally we conclude in section \ref{CON}. This work also has few appendices that provide explicit formulas used in the main text.

\section{Non-Hermitian Dynamics and Keldysh Field Theory}
	\label{MODEL}
\subsection{Model}
\label{MM}
In this section we introduce our dimer model schematically represented in Fig. \ref{fig:cavity_schematic}. The coherent 
dynamics of the coupled cavities A and B are governed by the
Hamiltonian ($\hbar=1$):
\begin{equation}\label{hamil}
	H= \omega_a N_a + \omega_b N_b + J (a^\dagger b + b^\dagger a)
\end{equation}
where $N_a = a^\dagger a$  and $N_b = b^\dagger b$ represent the photon 
number operators. $\omega_{a}, \omega_b$ are respective energies and $J$ is the tunneling parameter. Next, we  establish the symmetry constraints of the system under the action of  parity operator $\mathcal{P}$, which interchanges the 
gain and loss cavities; and the time-reversal operator $\mathcal{T}$ 
on the bosonic modes $a$ and $b$ as follows \cite{naikoo2019quantum}:
\begin{align}
	\mathcal{P} &: a \leftrightarrow -b, \quad 
	a^\dagger \leftrightarrow -b^\dagger, \\
	\mathcal{T} &: a \leftrightarrow a, \quad 
	a^\dagger \leftrightarrow a^{\dagger }, \quad 
	b \leftrightarrow b, \quad 
	b^\dagger \leftrightarrow b^{\dagger }.
\end{align}
It should be noted that the minus sign appearing in the $\mathcal{P}$ 
operation is adopted by convention, so that the definition reduces to 
the standard parity operation when the two modes are identical. 
Furthermore, the action of the time-reversal operator $\mathcal{T}$ 
additionally flips the sign of the imaginary unit, i.e., 
$\mathcal{T}: i \rightarrow -i$. Demanding $\mathcal{PT}$ invariance 
of the Hamiltonian (\ref{hamil}) i.e $\mathcal{PT}$ symmetry of the system as $(\mathcal{PT}) H (\mathcal{PT})^{-1} = H $ imposes the constraint that the resonance 
frequencies of the two modes must be degenerate: $
\omega_a = \omega_b = \omega_0 $,
which is a fundamental requirement for $\mathcal{PT}$ symmetry to 
hold.

To model the non-Hermitian nature of the setup, we consider an 
open-system configuration where cavity $A$ is subject to 
single-particle gain and cavity $B$ experiences single-particle loss. 
These non-unitary processes are formally described by the Lindblad 
master equation for the density matrix $\rho$ \cite{hp,rivas} and is given by the dissipator:
\begin{equation}
	\mathcal{D}[\rho] =  \sum_i \left( 2 L_i \rho L_i^\dagger -		\{L_i^\dagger L_i, \rho\} \right),
\end{equation}
The operators $L_i$ are known as Lindblad operators and $\{.,.\}$ is the anti-commutator. The particle gain is modeled by the Lindblad operators $L_g= \sqrt{\gamma_g} a^\dagger$ while the loss is represented by $L_l= \sqrt{\gamma_l} b$. For the total system (coherent evolution plus dissipation) to be consistent with the  $\mathcal{PT}$-symmetry condition derived 
above,  we must have $
\gamma_g = \gamma_l = \gamma $, 
ensuring that the gain and loss rates are equally balanced, a 
hallmark condition of $\mathcal{PT}$-symmetric open systems.

In addition to these dissipative processes, we consider cavity $A$ is subjected 
to a two-particle (parametric) drive. The corresponding driving 
Hamiltonian is given by:
\begin{equation}\label{drive}
	H_D = \frac{G}{2} \left( a^2 + a^{\dagger 2} \right)
\end{equation}
where $G$ represents the strength of the nonlinear driving field. 
Crucially, the introduction of this parametric drive explicitly 
disrupts the exact $\mathcal{PT}$ symmetry of the system as $(\mathcal{PT}) H_D (\mathcal{PT})^{-1} \ne H_D $. The transformation maps the drive from cavity $A$ to cavity $B$, because the physical drive is only present in cavity $A$ ($G_a = G, G_b = 0$), the parity operation is not compensated for by the time-reversal operation. This lifts the non-Hermitian degeneracy and initiating a steady-state population 
imbalance. The two-photon parametric drive considered in the present model can be realized experimentally using well-established techniques. In optical cavities, a $\chi^{(2)}$-nonlinear crystal pumped at approximately twice the cavity resonance frequency generates degenerate parametric down-conversion \cite{wu1986generation}, leading to the effective interaction $G(a^2+a^{\dagger 2})$. In superconducting circuit-QED platforms, an equivalent interaction can be engineered by periodically modulating the inductance of a SQUID or Josephson parametric amplifier at $2\omega_c$ \cite{krantz2016single}. Similar two-photon driving schemes have also been demonstrated in integrated photonic \cite{puri2017engineering} and optomechanical systems \cite{lemonde2016enhanced}. Consequently, the parametric interaction assumed in our model is experimentally accessible using current quantum photonic technologies.

\subsection{SK Field Theory}
\label{SKF}
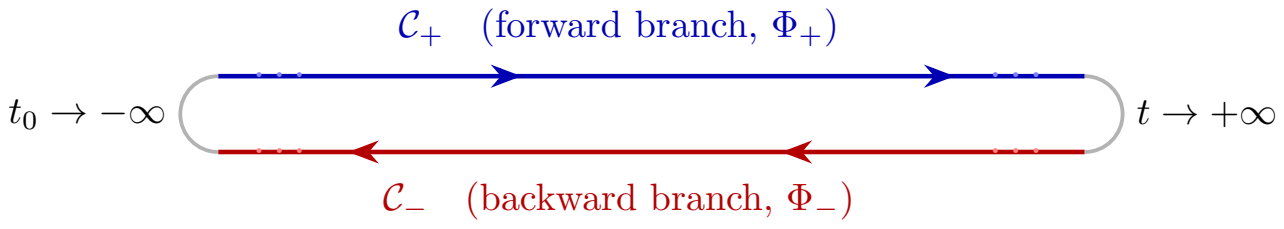
\begin{figure}[t]
	\centering
	\resizebox{\linewidth}{!}{
		\begin{tikzpicture}[
			>= {Stealth[length=8pt, width=6pt]},
			thick,
			decoration={
				markings,
				mark=at position 0.35 with {\arrow{>}},
				mark=at position 0.85 with {\arrow{>}}
			}
			]
			
			\def\xstart{-0.5}
			\def\xend{7.5}
			\def\yup{0.35}      
			
			\draw[postaction={decorate}, blue!70!black, line width=1.2pt]
			(\xstart, \yup) -- (\xend, \yup);
			
			\draw[postaction={decorate}, red!70!black, line width=1.2pt]
			(\xend, -\yup) -- (\xstart, -\yup);
			
			\draw[gray!60, line width=1.0pt]
			(\xend, \yup) arc (90:-90:{\yup});
			
			\draw[gray!60, line width=1.0pt]
			(\xstart, \yup) arc (90:270:{\yup});
			
			\node[blue!70!black] at (3.2, \yup+0.45)
			{$\mathcal{C}_+$ \; (forward branch, $\Phi_+$)};
			\node[red!70!black]  at (3.2, -\yup-0.45)
			{$\mathcal{C}_-$ \; (backward branch, $\Phi_-$)};
			
			\node[left, black!100] at (\xstart-0.35, 0) {$t_0 \to -\infty$};
			
			\node[right, black!100] at (\xend+0.35, 0) {$t \to +\infty$};
			
			\node at (\xend-0.6, \yup)  [blue!50]  {\large $\cdots$};
			\node at (\xend-0.6, -\yup) [red!50]   {\large $\cdots$};
			
			\node at (\xstart+0.6, \yup)  [blue!50]  {\large $\cdots$};
			\node at (\xstart+0.6, -\yup) [red!50]   {\large $\cdots$};
			
	\end{tikzpicture}}
	\caption{The Schwinger--Keldysh closed time contour $\mathcal{C}$.
			The forward branch $\mathcal{C}_+$ runs from $t_0$ to $t \to +\infty$
			and carries fields $\Phi_+$, while the backward branch $\mathcal{C}_-$
			returns from $t \to +\infty$ to $t_0$ and carries fields $\Phi_-$.
			At both turning points, the branches are joined smoothly to represent the trace over the initial state. The Keldysh rotation $ \Phi_{c/q}= (\Phi_+ \pm \Phi_-)/\sqrt{2}$ recombines these into classical ($\Phi_c$) and quantum ($\Phi_q$) fields.}
	\label{fig:keldysh-contour}
\end{figure}
 We now apply SK field theoretic technique \cite{kamenev,torre,sieberer} to our problem.  As the present model is quadratic and thus exactly solvable and the physical observables can equally be  obtained using quantum Heisenberg-Langevin equations \cite{wang2023non,perina2022quantum}. The SK field theoretic technique employed is not mere a  computational simplicity but  the ability that it can be directly generalized to interacting theory where Heisenberg-Langevin equations become intractable .  Furthermore, it provides a unified description of spectral properties, response functions, fluctuations, and steady-state correlations within a common non-equilibrium field-theoretic framework.

The core concept of the SK technique is to evaluate time evolution along a closed contour comprising a forward and backward branch, ensuring that the fields coincide at $t=\infty$(Fig.~\ref{fig:keldysh-contour}). Let $|\Phi\rangle$ denote a coherent state representing a general quantum system. The SK action is then defined through the partition function \cite{kamenev,torre,sieberer,farooq2025non}:

\begin{equation}\label{Partition func}
	Z = \int \mathcal{D}[\bar{\Phi}_+, \Phi_+, \bar{\Phi}_-, \Phi_-] e^{i S_{SK}[\bar{\Phi}_+, \Phi_+, \bar{\Phi}_-, \Phi_-]},
\end{equation}
where the functional integration measure is defined as: $\mathcal{D}[\bar{\Phi}_+, \Phi_+, \bar{\Phi}_-, \Phi_-] = \lim_{N \to \infty} \prod_{n=0}^N \frac{d\bar{\Phi}_{+,n} d\Phi_{+,n}}{\pi} \frac{d\bar{\Phi}_{-,n} d\Phi_{-,n}}{\pi}$. $S_{SK}$ represents the total SK action. The fields $\Phi_+$ and $\Phi_-$ reside on the forward and backward branches of the Keldysh time contour, respectively, with $\bar{\Phi}$ representing the complex conjugate. We further simplify this action via the Keldysh rotation, which transforms the contour fields into a new basis $\Phi_c = \frac{\Phi_+ + \Phi_-}{\sqrt{2}}, \quad \Phi_q = \frac{\Phi_+ - \Phi_-}{\sqrt{2}}$. These are designated as the classical ($\Phi_c$) and quantum ($\Phi_q$) fields. This terminology arises because $\Phi_c$ acquires a non-vanishing macroscopic expectation value, whereas the expectation value of $\Phi_q$ strictly vanishes. Analogous relations hold for the conjugate fields, yielding $\bar{\Phi}_c$ and $\bar{\Phi}_q$.
Mapping this general formalism onto our specific non-hermitian quantum system, we replace the generic field $\Phi$ with the respective variables for the two cavity modes, $a$ and $b$. By applying the Keldysh rotation to both modes (yielding $a_c, a_q$ and $b_c, b_q$, along with their conjugates $\bar{a}_c, \bar{a}_q$ and $\bar{b}_c, \bar{b}_q$), we can decompose the total effective action of the system into the local cavity contributions and their mutual interaction:
\begin{equation}
	S_{SK}= S_a + S_b + S_{ab}
\end{equation}
By transforming into the frequency domain, we can express the total Schwinger-Keldysh action in a compact matrix form:
\begin{equation}\label{action}
	S_{SK}=\int \frac{d\omega}{2\pi} V^\dagger(\omega)
	\begin{pmatrix}
		0&D^A(\omega)\\
		D^R(\omega)&D^K
	\end{pmatrix}V(\omega).
\end{equation}
The Nambu spinor  $	V(\omega) = \begin{pmatrix} \Psi_c(\omega) , \Psi_q(\omega) \end{pmatrix}^T $ with $\Psi_\alpha(\omega) = \begin{pmatrix} a_\alpha(\omega), \bar{a}_\alpha(-\omega), b_\alpha(\omega), \bar{b}_\alpha(-\omega) \end{pmatrix}^T$ with $T$ representing the transpose operation and $\alpha=(c,q)$. 
The matrices $D^R(\omega)$, $D^A(\omega)$, and $D^K$ in the action represent the inverse retarded, inverse advanced, and inverse Keldysh Green's functions, respectively. These matrices dictate the linear dynamics and fluctuation-dissipation properties of the system, and are given as:
\begin{align}
	\label{inv_r}
	\scriptsize
	D^{R}(\omega)=
	\begin{pmatrix}
		\omega-\omega_{0}-i\gamma & -G & -J & 0 \\
		-G & -\omega-\omega_{0}+i\gamma & 0 & -J \\
		-J & 0 & \omega-\omega_{0}+i\gamma & 0 \\
		0 & -J & 0 & -\omega-\omega_{0}-i\gamma
	\end{pmatrix}
\end{align}
The inverse advanced Green's function is related to the retarded component via Hermitian conjugation, such that $D^A(\omega) = [D^R(\omega)]^\dagger$. The inverse Keldysh matrix $D^K$, which encapsulates the quantum fluctuations and the dissipation introduced by the balanced gain and loss mechanisms, is given by $ D^K = 2i \gamma I_{4\times 4}$, ($I_{4\times 4}$ is 4 dimensional identity matrix). The retarded ($G^R(\omega)$) and Keldysh ($G^K(\omega)$)  Green's functions  are calculated as
\begin{eqnarray}\label{k-com}
	\!\!\!\!\!	G^R(\omega)= [D^R(\omega)]^{-1}, ~G^K(\omega)= - G^R(\omega)D^K G^A(\omega)
\end{eqnarray}
 All the steady state correlations and covariance matrix are obtained from the Keldysh component of the Green's function $G^K(\omega) $, thus providing a unified framework for analyzing the spectral and fluctuation properties in non-equilibrium settings.

\subsection{Spectrum}
\label{SPEC}
The spectrum can be found by putting determinant of inverse retarded Green's function equal to zero i.e ${\rm det}[D^R(\omega)]=0$, that is equivalent to saddle point approximation in our case.  We now vary the action with respect to quantum components of the field i.e. 
$\frac{\delta S}{\delta \bar{\Psi}_q}|_{\Psi_q=0} = 0$ with $\Psi_c=\Psi_c^0 $. The resulting dynamics for the classical expectation values of the fields $\Psi_c^0$ can be compactly expressed in the time domain as $
i \partial_t \Psi_c^0 = M  \Psi_c^0$, 
where the non-Hermitian system matrix $M$ is defined as:
\begin{equation}
	M = \begin{pmatrix} 
		\omega_0 + i\gamma & G & J & 0 \\
		-G & -\omega_0 + i\gamma & 0 & -J \\
		J & 0 & \omega_0 -i\gamma & 0 \\
		0 & -J & 0 & -\omega_0 - i\gamma 
	\end{pmatrix}
\end{equation}
The spectrum of the system is determined by the characteristic equation $\det(M - \lambda I) = 0$. The matrix $M$ plays the role of an effective non-Hermitian dynamical matrix whose eigenvalues $\lambda$ determine the stability spectrum of the system. Within this framework, the system resides in the unbroken $\mathcal{PT}$-symmetric \cite{,bender2007making,el2018non} phase when the eigenvalues of $M$ occur in real pairs with vanishing imaginary parts \cite{zhang2021driven}. Physically, this condition corresponds to a regime where the effective gain and loss are perfectly balanced, preserving the stationary nature of the modes despite the non-Hermitian components of the Hamiltonian. 

\begin{figure}[t]
	\includegraphics[width=4cm]{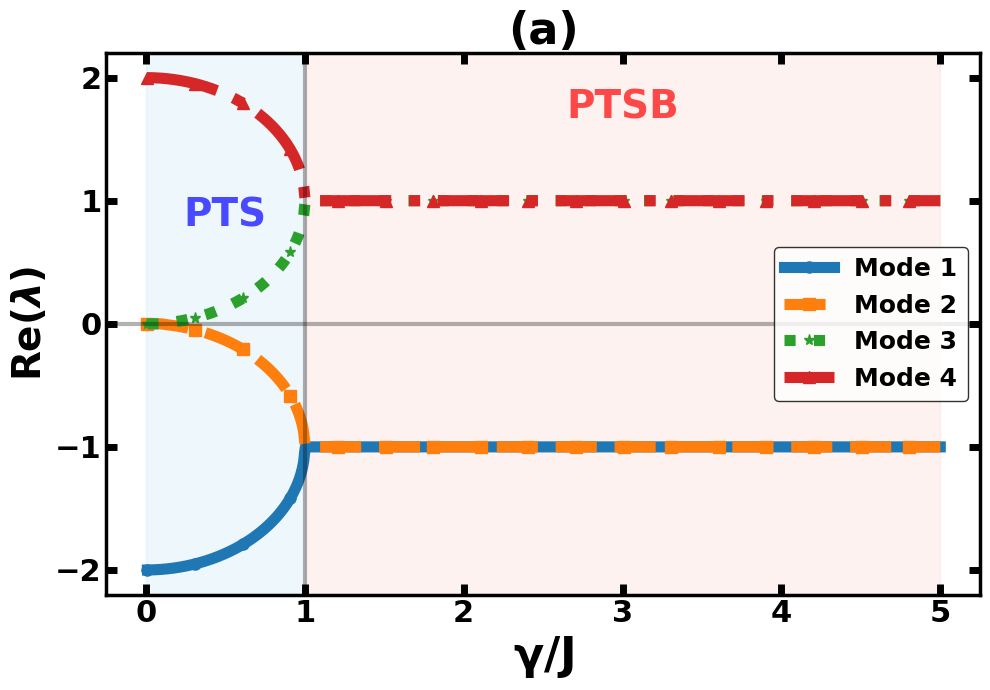}\hspace{0.1cm}\includegraphics[width=4cm]{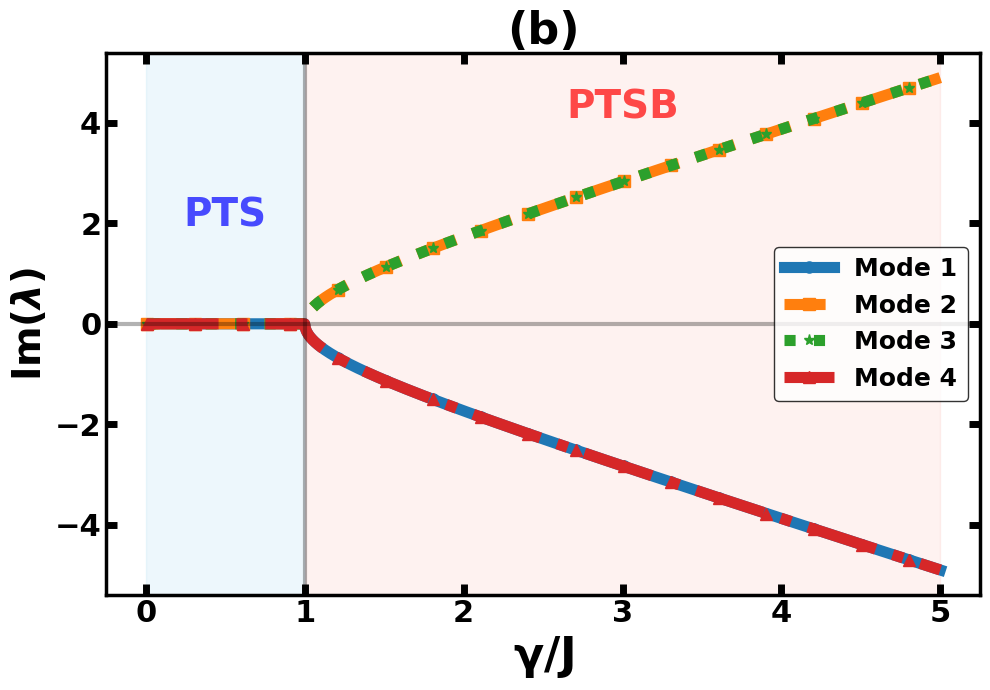} \vspace{0.1mm}\\
	\includegraphics[width=4cm]{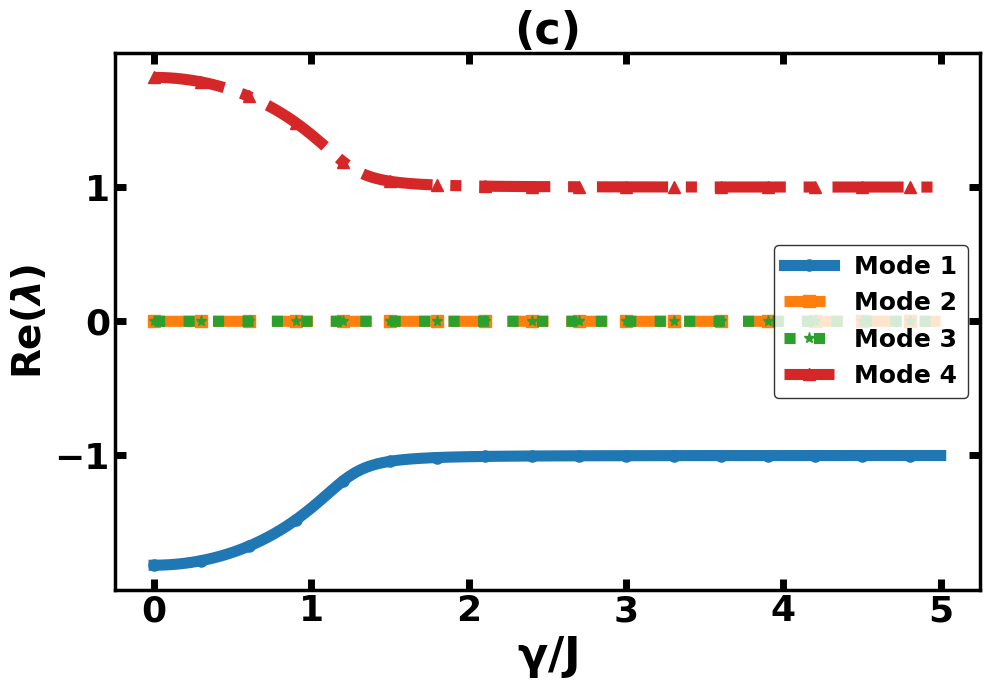}\hspace{0.1cm}\includegraphics[width=4cm]{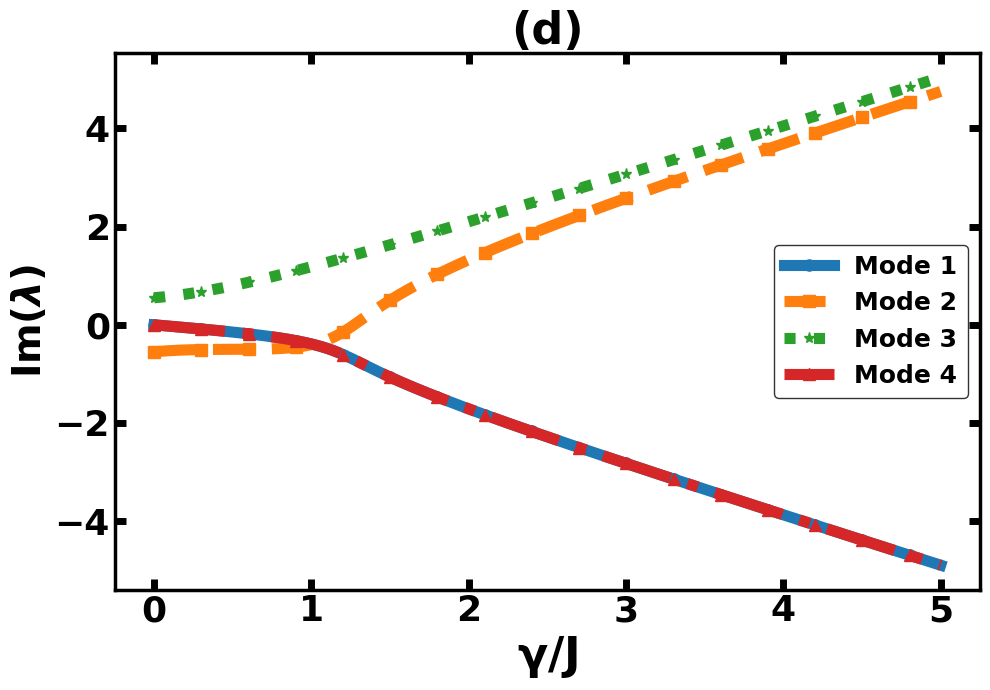}
	\caption{Eigenvalues of the matrix $M$. (a) real  and (b) imaginary  parts of the eigenvalues $\lambda $ (for $G=0$) as a function of the normalized dissipation $\gamma/J$. The vertical dashed line at $\gamma/J = 1$ marks the exceptional point (EP) where eigenvalues and eigenvectors coalesce.  For $G\ne 0$  we have real part of spectrum given by (c) and imaginary part by (d). For the numerical analysis throughout this work, we set $\omega_0 = 1$.}
	\label{fig:PT_spectrum}
\end{figure}

As illustrated in Fig.~\ref{fig:PT_spectrum},  we analyze the eigenvalue spectrum of the dynamical matrix $M$. In the absence of the parametric drive $G = 0$, this spectrum reveals a spontaneous $\mathcal{PT}$-symmetry breaking transition that fundamentally dictates the dynamic and steady-state behavior of the coupled cavities. In the regime of weak dissipation ($\gamma/J < 1$), the undriven system operates within the exact $\mathcal{PT}$-symmetric phase. As shown in the spectrum, the eigenvalues exhibit distinct real components, $\mathrm{Re}(\lambda)$, while their corresponding imaginary components, $\mathrm{Im}(\lambda)$, strictly vanish. Physically, this represents a hybridized regime where the eigenmodes are purely oscillatory. The coherent inter-cavity coupling $J$ outpaces the local dissipation and gain rates, allowing excitations to be exchanged and distributed across the system without experiencing net amplification or decay. As the relative dissipation increases, the system encounters an exceptional point (EP) at the critical threshold $\gamma/J = 1$. At this non-Hermitian degeneracy, both the eigenvalues and their corresponding eigenvectors coalesce, marking the boundary of the exact symmetry phase.

As we turn on drive $G$ ($G>0$), this balance is explicitly broken as shown in figures \ref{fig:PT_spectrum}(c) and  \ref{fig:PT_spectrum}(d). By tuning $G$ to non-zero values, the local perturbation actively breaks the $\mathcal{PT}$-symmetry of the system and completely removes EP degeneracy. As a result, the eigenvalue spectrum evolves continuously without any coalescence with increase in dissipation $
	\gamma/J$. The real parts of the eigenvalues vary smoothly, while the imaginary parts split into distinct amplifying and decaying branches, reflecting the competition between coherent tunneling, balanced gain--loss processes, and parametric amplification. 
	The absence of the EP implies that the driven system no longer undergoes the conventional $\mathcal{PT}$-symmetry-breaking transition characteristic of the undriven cavity dimer. Instead, the excitation spectrum exhibits a smooth crossover between distinct non-equilibrium dynamical regimes rather than a sharp non-Hermitian phase transition.


\subsection{Population Imbalance}
\label{PIM}
To characterize the system's behavior, we analyze the steady-state expectation values of the local number operators. We define the symmetry parameter $\Delta$ as the normalized population imbalance between the two subsystems \cite{huber2020emergence}:
\begin{equation}
	\Delta = \frac{|\langle \hat{a}^\dagger \hat{a} - \hat{b}^\dagger \hat{b} \rangle|}{\langle \hat{a}^\dagger \hat{a} + \hat{b}^\dagger \hat{b} \rangle}, \quad 0 \le \Delta \le 1.
\end{equation}
 Physically, $\Delta$ quantifies the degree of population imbalance in the steady state. Specifically, $\Delta$ probes cavity populations and does not in general measure the symmetry of the full steady state. We plot $\Delta$ for different values of $G$ in Fig. ~\ref{fig:order parameter}.

\begin{figure}[t]
	\includegraphics[width=5cm]{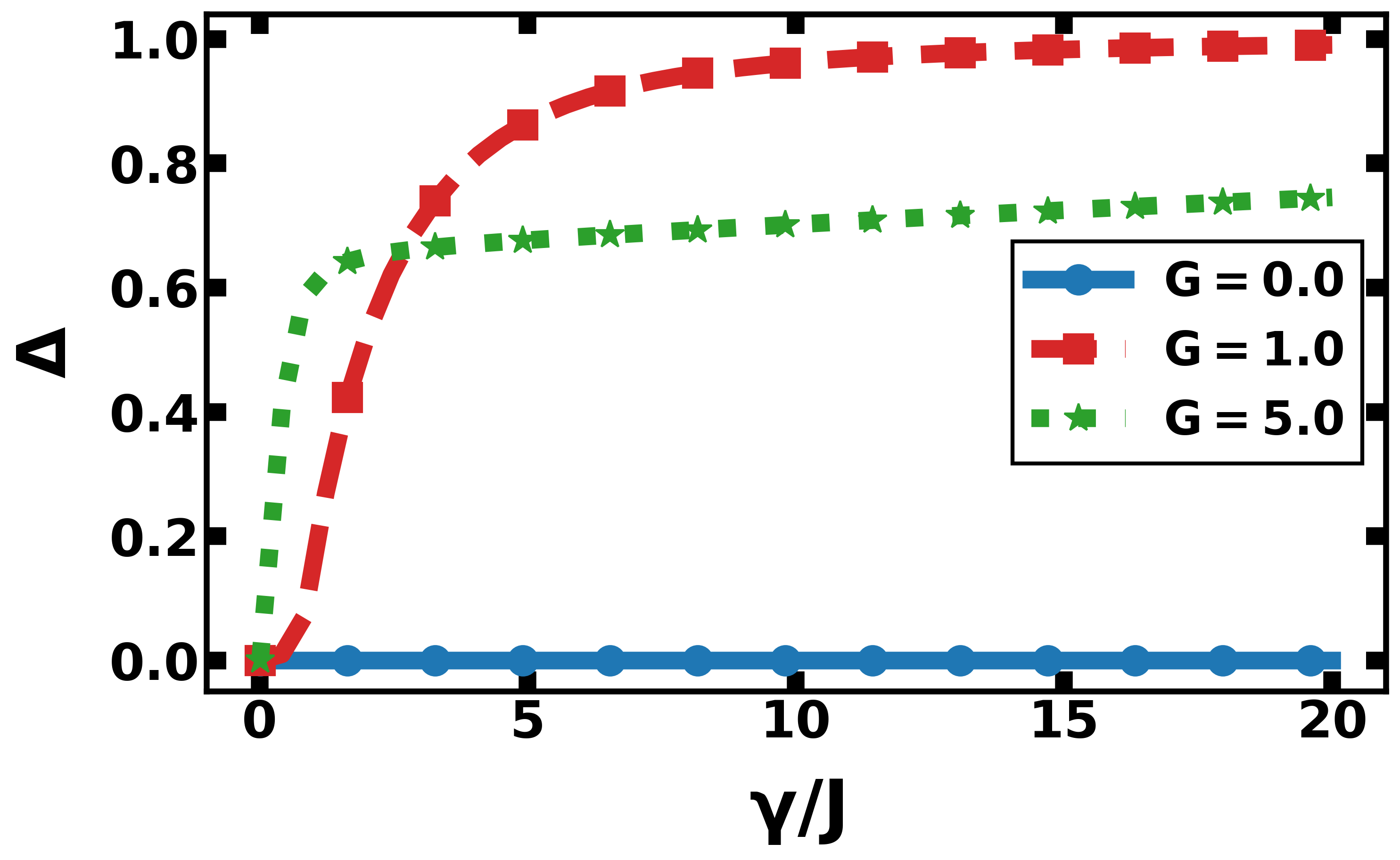}
	\caption{In the absence of the drive ($G=0$), the system remains balanced ($\Delta = 0$). For $G > 0$, the parametric drive induces a non-zero population imbalance that  tends to a limiting value in the strongly dissipative regime ($\gamma/J \gg 1$) due to the suppression of coherent photon exchange.}
	\label{fig:order parameter}
\end{figure}
In the absence of drive $G=0$, the coherent tunneling $J$ effectively redistributes photons between the cavities and maintains symmetric population distribution with balanced loss and gain that results in 	
the zero population imbalance i.e. $\Delta=0$. As we turn on the external drive $G\ne 0$, a non-zero population imbalance is created that tends to a limiting value at higher values $\gamma/J$. The finite drive implements two photon driving process   that enhances the  influence in gain cavity leading to progressive increase in population imbalance with increase in $\gamma/J$. The steady state distribution of photons in this regime is governed by the competition between $J$ , $G$ and $\gamma$. 

From Fig. \ref{fig:order parameter}, we observe that for small values of $G$ ($G=1$),  $\Delta$ increases gradually with the increase in gain-loss strength $\gamma/J$ and finally settles  to a finite value (tends 1) implying photon localization in gain cavity . At stronger values of $G$, the population imbalance $\Delta$  grows more rapidly. This implies the drive effectively amplifies the photon generation \cite{withoutdiss} and therefore making steady state more sensitive to gain-loss processes. Consequently, the transition from a nearly symmetric population distribution to a gain-dominated regime occurs at smaller values of the gain–loss parameter. The emergence of a population imbalance at large  $\gamma/J$ is consistent \cite{huber2020emergence} with the suppression of inter-cavity correlations observed in the entanglement plots (see Fig. \ref{fig:entanglement} ), as strong localization of photons in the gain cavity reduces the strength of quantum correlations between the two modes \cite{naikoo2019quantum,cao2020reservoir} .

 The lower limiting value of $\Delta$ for  $G=5$ can be interpreted in the following way. Since, parametric drive and loss-gain continuously inject and remove photons, the total number of photons is not conserved. Instead, this imbalance reflects degree of enhancement or suppression of photon between cavities. Furthermore, once the parametric drive removes the exceptional-point degeneracy, the steady-state population difference is governed by the competition between localization induced by amplification and delocalization induced by tunneling and quantum fluctuations.

	The localization-delocalization dynamics revealed by the population imbalance has important consequences for the quantum correlations discussed below. In particular, the degree of photon redistribution between the cavities determines the strength of inter-cavity correlations, while the parametric drive simultaneously generates squeezing and correlated photon pairs. Consequently, the steady-state entanglement and purity emerge from the same competition among coherent tunneling, gain-loss processes, parametric amplification, and quantum fluctuations that governs the Zeno-like and anti-Zeno-like behavior.

	\section{Non-classical properties}	
	\label{NCP}
	
	\subsection{Quantum Zeno-Like Physics}
	\label{QAZ}
	The quantum Zeno effect represents the continuous observation or measurement of a quantum system can effectively inhibit evolution \cite{misra1977zeno}. In other words, quantum Zeno effect describes freezing out the dynamics of system. In contrast, quantum anti-Zeno  effect represents the enhancement of dynamic evolution induced by frequent measurements. 
	The quantum Zeno  and anti-Zeno effects have been observed experimentally in atomic \cite{stannigel2014constrained} and photonic systems \cite{liu2023engineering} and has practical implications for controlling quantum state transitions \cite{li2018quantum} and stabilizing qubits \cite{nourmandipour2016quantum}, and designing error-resistant quantum technologies. The quantum Zeno effect has been exploited to prolong the lifetimes of molecular states and to enhance spectroscopic precision among other applications \cite{fischer}.
	
	 Since, dynamics of the model considered is controlled by competition between loss-gain, parametric drive and coherent tunneling, therefore we look for Zeno-like physics instead of localization-delocalization entirely induced by Zeno/anti-Zeno effects.  We employ short time expansion for \textit{survival amplitude} and  \textit{witness} to explore  these effects. Assume a quantum system prepared in the initial state \(\ket{\psi_0}\), the survival amplitude  is defined as the probability amplitude to remain in the same state at time \(t\) and is given by 		
	\begin{equation}
		\mathcal{A}(t) = \langle \psi_0 | \psi(t) \rangle = \langle \psi_0 | e^{-iH_{\text{eff}} t} | \psi_0 \rangle,
	\end{equation}
	where \(H_{\text{eff}}\) is an effective non‑Hermitian Hamiltonian that incorporates the effects of loss and gain. It can be shown that it is directly related to the retarded Green's function \(\mathcal{A}(t) = i G^R(t)\).
	Therefore, for an excitation initially created in mode $a$ (or $b$), the survival probability is given by 
	\begin{equation}\label{surv}
		P(t) = |\mathcal{A}(t)|^2 = |G^R_{a (b)}(t)|^2.
	\end{equation}
	
	Since, we need to find an effective decay rate for at short time scales to figure out  Zeno/anti-Zeno-like effect, it is imperative to make short time expansion of $P(t)$. 
	For sufficiently short times, the survival probability can be expanded as
	\begin{equation}\label{surv2}
		P(t) \approx 1 - \Gamma_{\text{eff}} t + \mathcal{O}(t^2),
	\end{equation}
	where \(\Gamma_{\text{eff}}= -\frac{dP(t)}{dt}|_{t=0}\) is the effective decay rate. Using the relation to the retarded Green's function, one finds ( for derivation see appendix A):
	\begin{equation}\label{effr eqn }
		\Gamma_{\text{eff}}^{a(b)} = -\left.\frac{dP}{dt}\right|_{t=0} = -2\,\text{Im}\left[ \int_{-\infty}^{\infty} \frac{d\omega}{2\pi}~ \omega ~ G^R_{a(b)}(\omega) \right],
	\end{equation}
	where \(G^R_{a(b)}(\omega) = \int dt\, e^{i\omega t} G^R_{a(b)}(t)\) is the Fourier transform. $G^R_{a(b)}(\omega)$ provides the effective description of individual cavities $A(B)$ (see Appendix B). This expression shows that \(\Gamma_{\text{eff}}\) is determined by the frequency moments of the retarded Green's function.
	\begin{figure}[t]	
		\includegraphics[width=4cm]{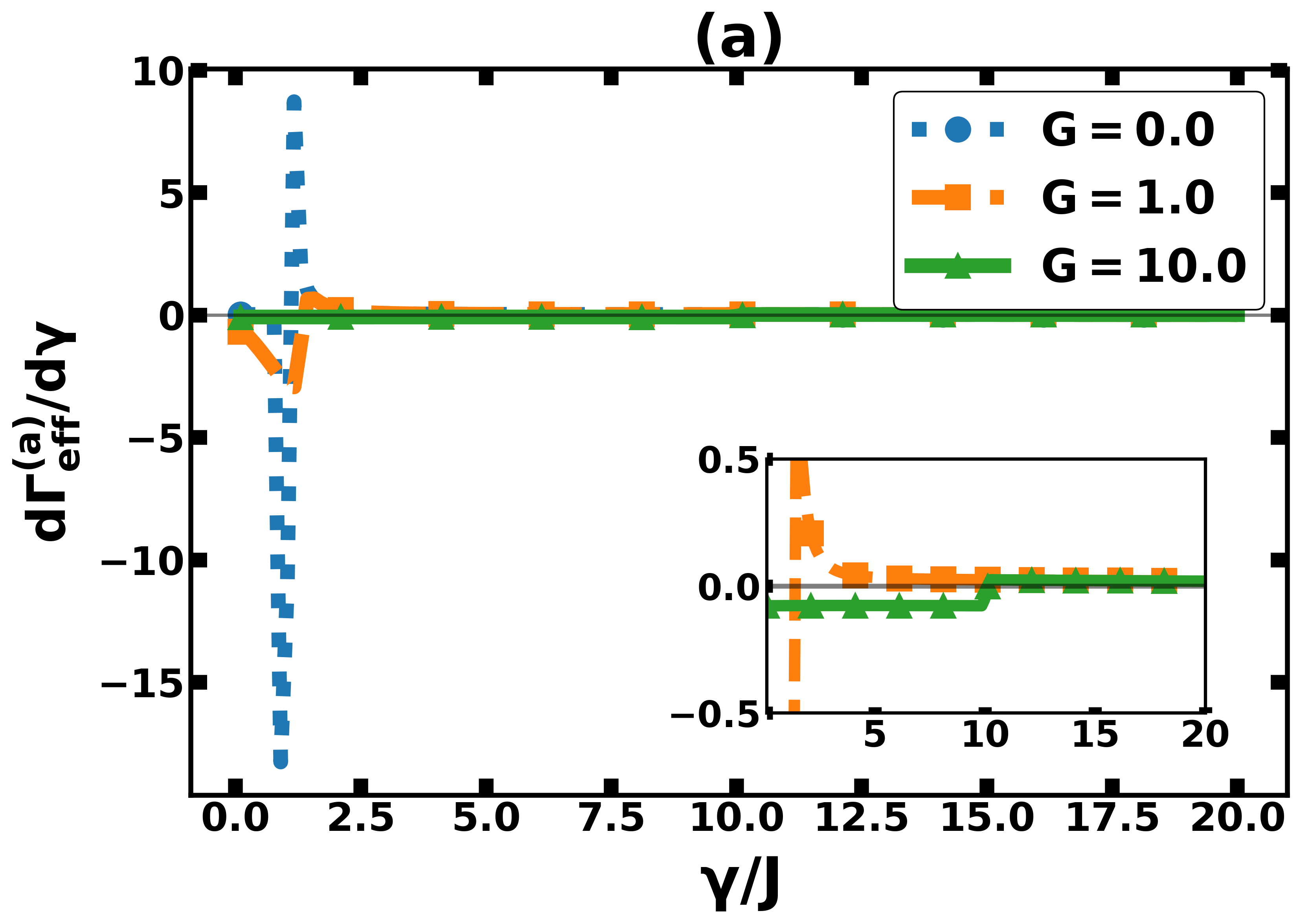}\hspace{0.1cm}
		\includegraphics[width=4cm]{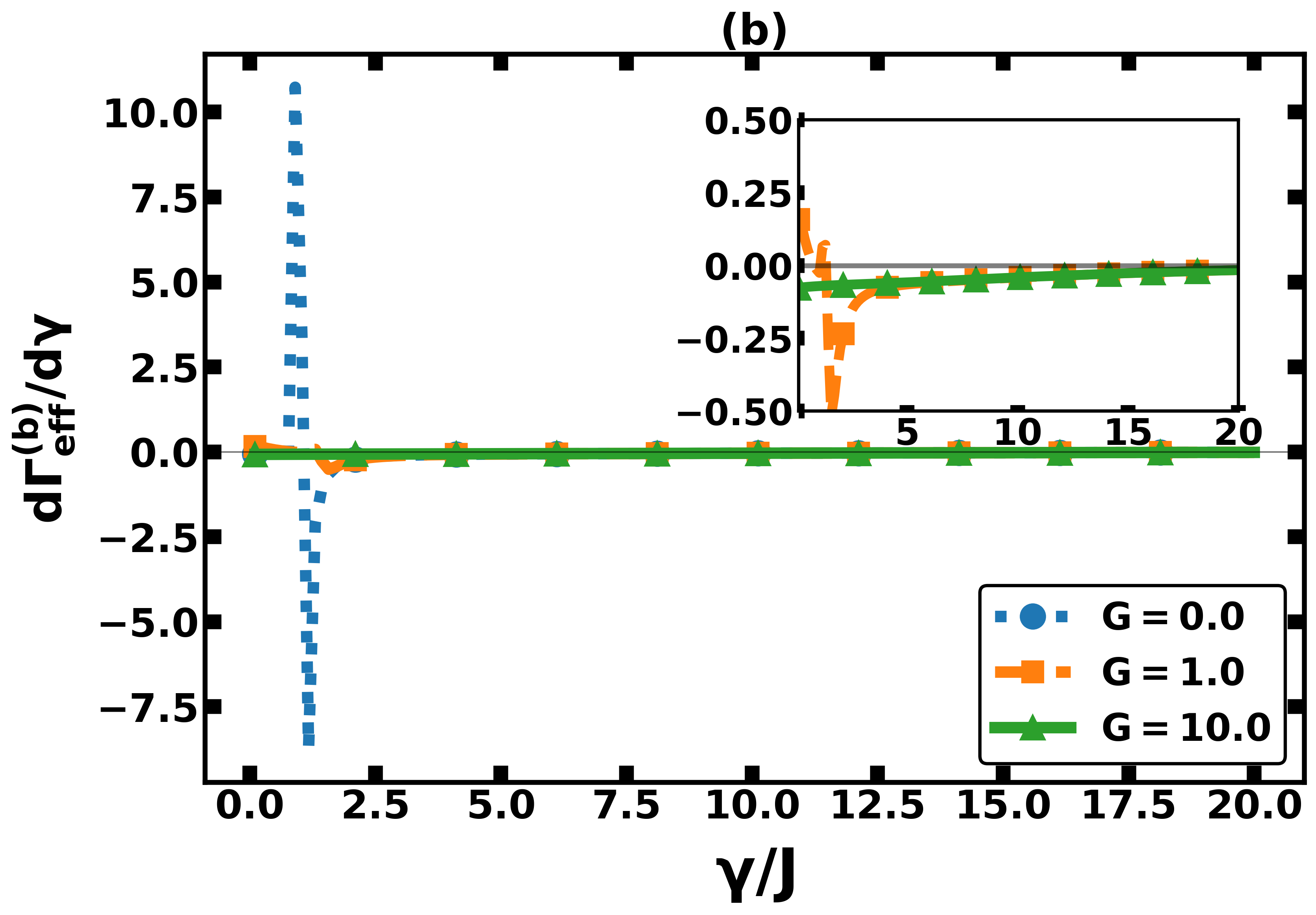}
		\caption{ Dynamics of the effective decay rate. (a) Effective decay rate $\Gamma_{eff}/\gamma$ for the a-type field as a function of the dissipation-to-coupling ratio $\gamma/J$ for varying parametric drive strengths $G$. (b) Effective decay rate $\Gamma_{eff}/\gamma$ for the b-type field. Insets provide a magnified view of the crossover regions and the vanishing of the effect in the strong dissipation region. }
		\label {eff rate}
	\end{figure}
	    $\Gamma_{\text{eff}}$ essentially quantifies the enhancement or suppression of cavity population thus providing a signature for Zeno/anti-Zeno-like physics in short time limit. The positive value of  $\Gamma_{\text{eff}}$ indicates enhanced excitation distribution, thus anti-Zeno-like effect, while the Zeno-like behaviour i.e. suppression of photons corresponds to negative value of $\Gamma_{\text{eff}}$. The crossover between these regimes  correspond to  \(\frac{d \Gamma_{\text{eff}} }{d \gamma}=0\). The anti-Zeno-like  effect is given by 
	\(\frac{d \Gamma_{\text{eff}} }{d \gamma}>0\)
	while \(\frac{d \Gamma_{\text{eff}} }{d \gamma}<0\) implies the Zeno-like effect.

	We can observe from Fig.~\ref{eff rate}, the effective decay rate $\Gamma_{eff}$ exhibits complex spectral dynamics as a function of the dissipation-to-coupling ratio $\gamma/J$. In absence of drive $G=0$, the normalized decay rate displays sharp fluctuations and extrema in the vicinity of the exceptional point (EP) at $\gamma/J \approx 1$, where the spontaneous $\mathcal{PT}$-symmetry breaking occurs. These extrema represent the critical thresholds where the system transitions between Zeno and anti-Zeno-like  behaviors. Also, it is observed that increasing the parametric drive strength $G\ne 0$ significantly shifts these decay profiles for both the cavity $A$ and cavity $B$.
	
	Next, we  quantify these effects in the steady state, we employ the witness parameter called as Zeno parameter $\xi$, defined as \cite{thapliyal,thapliyal2}
	\begin{equation}
		\xi_{a(b)}=\frac{\langle N_{a(b)} \rangle-\langle N_{a(b)} \rangle|_{J=0}}{\langle N_{a(b)} \rangle},
	\end{equation}
	where $N_{a(b)}$ is the number density for $a(b)$- fields (see Appendix A). The value of $ \xi $ determines whether the system exhibits Zeno or anti-Zeno-like  dynamics. A positive value of $ \xi $ corresponds to the anti-Zeno-like effect, indicating an enhancement in the average photon number of the bosonic mode with the probe field. Conversely, a negative value of $\xi $ signifies the Zeno-like effect, which results in a suppression of the average photon number.  In Keldysh formalism, Zeno parameter $\xi$ can be written as \cite{farooq2025non}:
	\begin{eqnarray}
		\label{ZENO}
		\xi			&=& \frac{ i\int d\omega \Big[G_{11}^K(\omega,J)- G_{11}^K(\omega,J=0)\Big]   }{i\int d\omega G_{11}^K(\omega,J)-1}.
	\end{eqnarray}

	\begin{figure}[t]
		\includegraphics[width=4cm]{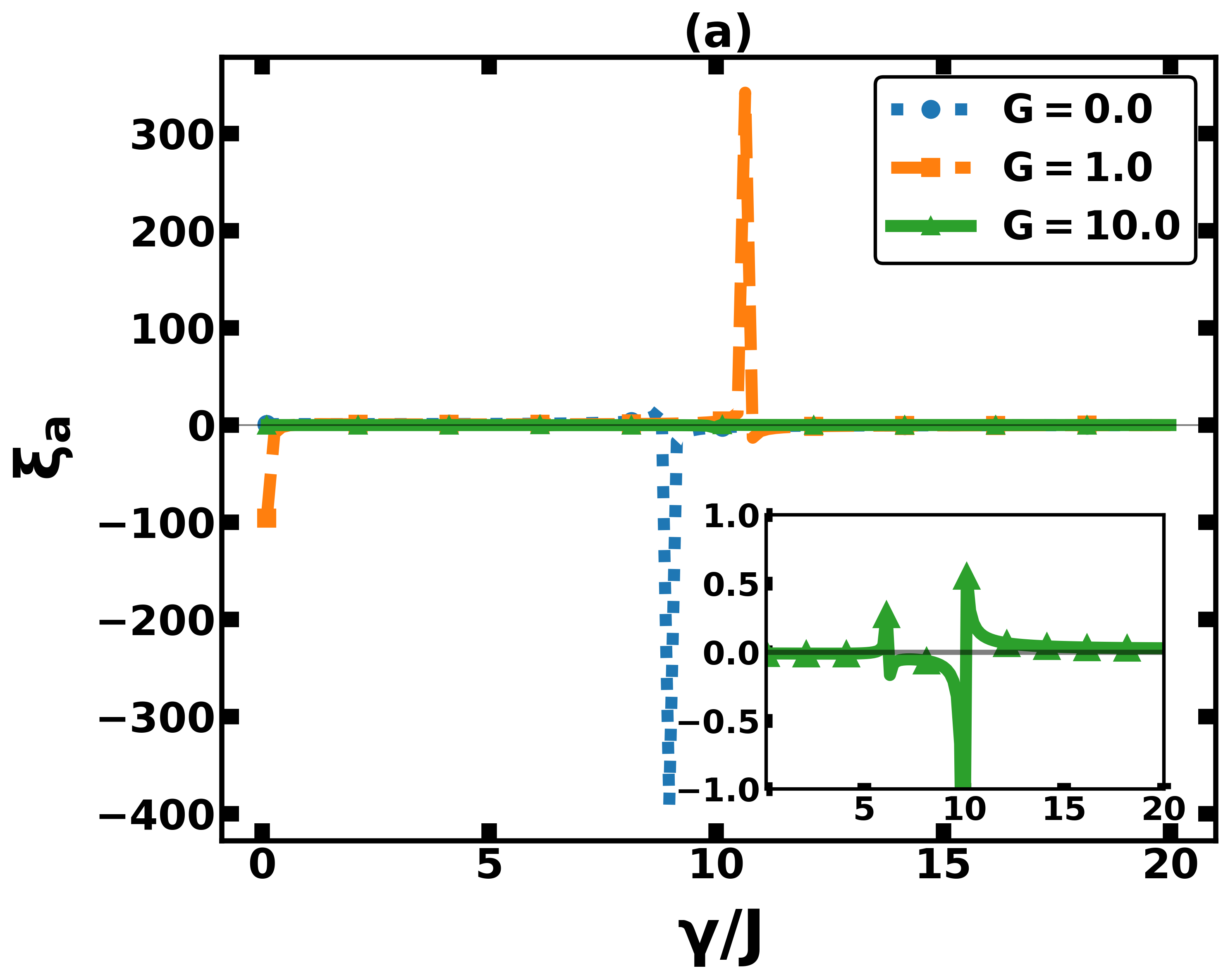}\hspace{0.cm}
		\includegraphics[width=4cm]{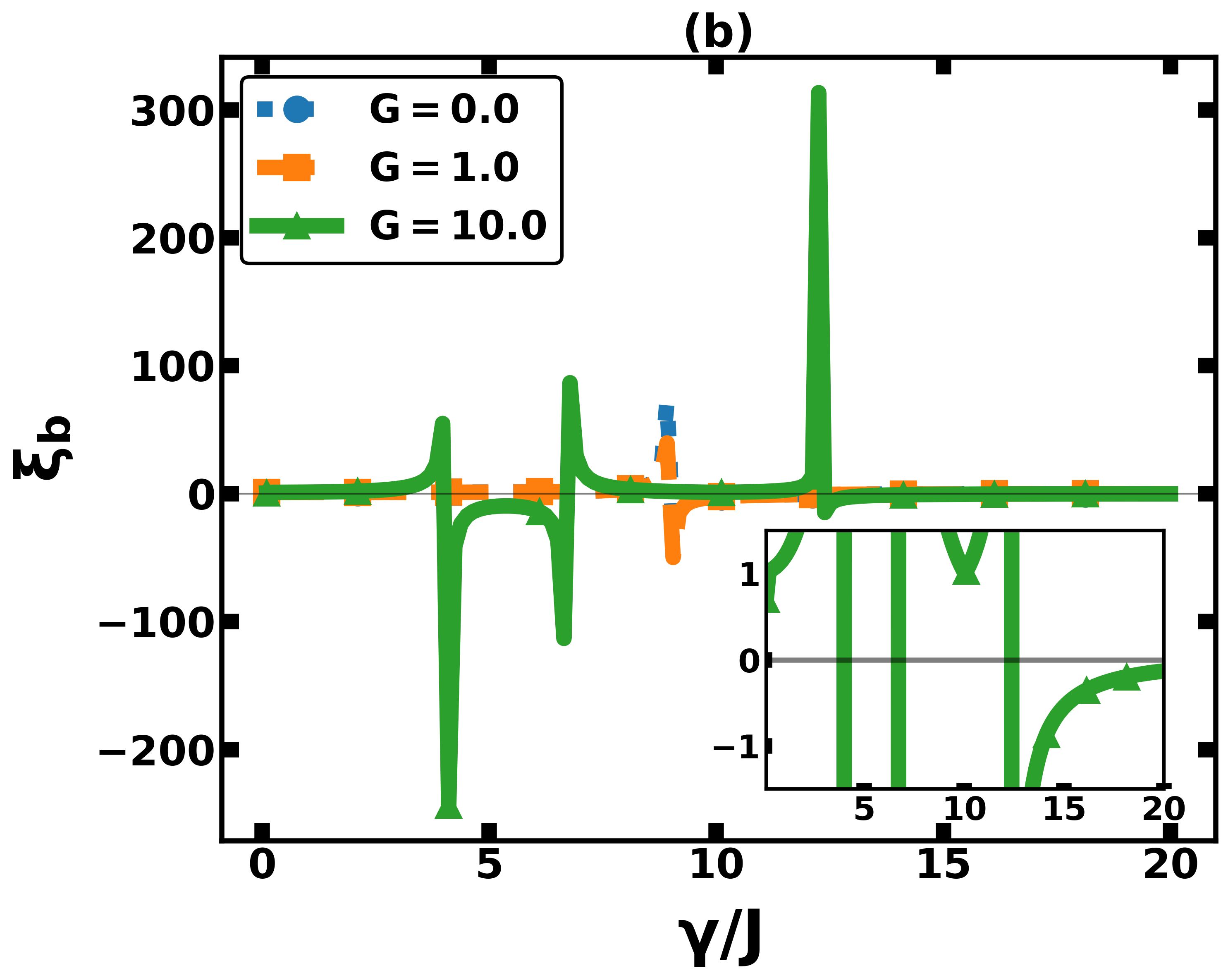}
		\caption{Steady-state Zeno and anti-Zeno parameters. (a) Zeno parameter $\xi_{a}$ for the a-type field versus the normalized dissipation $\gamma/J$ for different driving constants $G$. The transition from the Zeno-like regime ($\xi < 0$) to the anti-Zeno like regime ($\xi > 0$) is observed as the parametric drive increases. (b) Zeno parameter $\xi_{b}$ for the b-type field. The negative values of $\xi$ signify the suppression of the average photon number ( quantum Zeno-like effect), while positive values indicate enhancement due to inter-cavity coupling (anti-quantum Zeno-like effect). Insets provide a magnified view of the crossover regions and the vanishing of the effect in the strong dissipation region. }
		\label {fig1}
	\end{figure}
	
	In Fig. \ref{fig1}, we plot Zeno parameter $\xi$ with respect to $\gamma/J$ for different values of $G$. We observe from the Fig.~(\ref{fig1}a)  that for cavity $A$, the system initially resides in the Zeno-like regime but transitions to the  anti-Zeno-like regime as the parametric drive $G$ is increased, that is, by increasing the parametric drive, we inject more photons into the cavity $A$ which forces the cavity to reside in anti-Zeno-like regime. Similarly, Fig.~(\ref{fig1}b) shows that the cavity $B$ finally resides in Zeno-like regime as can also be verified from Fig.~(\ref{eff rate}b) as the cavity $B$ is lossy in the strongly dissipative regime ($\gamma/J \gg 1$).
	
	Next, we observe an  apparent difference between the behavior of the effective decay rate $\Gamma_{\text{eff}}$ (Fig. \ref{eff rate}) and the steady-state Zeno parameter $\xi$ (Fig. \ref{fig1}) originates from the fact that these quantities probe distinct dynamical regimes of the system. The effective decay rate is defined through the short-time expansion of the survival probability and therefore characterizes the instantaneous suppression or enhancement of decay, which is the conventional signature of the quantum Zeno and anti-Zeno effects. In contrast, the Zeno parameter $\xi$ is defined in terms of steady-state populations and reflects the long-time balance between coherent tunneling, parametric amplification, and dissipative gain–loss processes. In the present non-Hermitian driven system, the parametric drive continuously injects photons and modifies the population dynamics in a way that is not captured by short-time decay alone. As a result, a regime that exhibits reduced effective decay (Zeno-like behavior at short times) may still display an enhancement of steady-state population due to amplification processes, leading to an apparent mismatch between the two measures. This distinction highlights the breakdown of the direct correspondence between dynamical and steady-state definitions of Zeno physics in driven-dissipative systems.
	
	   It is important to note that the anti-Zeno-like behaviour is not due to consequence of photon generation alone. While the parametric drive increase the photon occupation even for $J=0$, no inter-cavity redistribution occurs without $J$. These dynamical regimes arise due to cooperative behaviour of amplification due to $G$ and exchange interaction due to $J$. The drive continuously generates photons while coupling enables redistribution.  As a consequence, the positive effective Zeno parameter reflects enhanced photon redistribution rather mere increased cavity population.

	\subsection{Intermode Entanglement}
	\label{ENT}
	We use entanglement Negativity $\mathcal{N}$ to quantify the  intermode entanglement between cavity $A$ and cavity $B$ \cite{gour2021entanglement,vidal2002computable}. Given that our system is described by a quadratic Hamiltonian and linear dissipation, the resulting steady state is Gaussian. This allows for a complete characterization of the system’s properties using the $4 \times 4$ covariance matrix $\sigma$, which captures the correlations between the quadrature operators \cite{gittsovich2010quantifying}. The elements of the covariance matrix $\sigma$ are defined via the 
	symmetric expectation values of the quadrature vector 
	$\hat{R} = (\hat{x}_a, \hat{p}_a, \hat{x}_b, \hat{p}_b)^T$:
	\begin{equation}\label{covariance matrix}
		\sigma_{ij} = \frac{1}{2} \langle \{ \hat{R}_i, \hat{R}_j \} 
		\rangle - \langle \hat{R}_i \rangle \langle \hat{R}_j \rangle,
	\end{equation}
	where the quadrature operators for each cavity mode are explicitly 
	defined as:
	\begin{eqnarray}\label{quadrature}
		\hat{x}_a &= \frac{1}{\sqrt{2}}(a + a^\dagger), \qquad 
		\hat{p}_a = \frac{1}{i\sqrt{2}}(a - a^\dagger), 
	\end{eqnarray}
	\begin{eqnarray}\label{quadrature2}
		\hat{x}_b &= \frac{1}{\sqrt{2}}(b + b^\dagger), \qquad 
		\hat{p}_b = \frac{1}{i\sqrt{2}}(b - b^\dagger).
	\end{eqnarray}

	In the steady state where $\langle \hat{R}_i \rangle = 0$, these correlations are efficiently computed within the Keldysh framework.
	In the Keldysh formalism, the equal-time correlation functions appearing in the covariance matrix can be directly obtained from the Keldysh Green’s function $G^K(\omega)$ .
	This covariance matrix splits into a $2 \times 2$ blocks (see appendix B):
	\begin{equation}
		\sigma = \begin{pmatrix} X & C \\ C^T & Y \end{pmatrix}
	\end{equation}		
	where $X$ and $Y$ describe the local fluctuations in cavities $A$ and $B$, respectively, and $C$ represents the inter-cavity correlations. The negativity $\mathcal{N}$ is determined by the smallest symplectic eigenvalue $\eta_-$ of the partially transposed covariance matrix. \cite{laurat2005entanglement}:		
	\begin{equation}
		\mathcal{N}=\max\left(0,\frac{1}{2\eta_-}-\frac{1}{2}\right)
	\end{equation}
	The symplectic eigenvalues are calculated using the invariant $\tilde{\Delta}(\sigma) = \det X + \det Y - 2\det C$ \cite{huber2020nonequilibrium}:
	\begin{equation}
		\eta_\pm =\sqrt{\frac{ \tilde{\Delta}(\sigma) \pm \sqrt{\tilde{\Delta}(\sigma)^2 - 4\det \sigma}}{2}}
	\end{equation}
	For a given  Gaussian state $\hat{\rho}$ characterized by its covariance matrix $\mathbf{\sigma}$, the purity $\mathscr{P}$ is defined as the trace of the squared density operator, which can be computed directly from the determinant of the covariance matrix \cite{paris2003purity}:
	\begin{equation}
		\mathscr{P} = \text{Tr}(\hat{\rho}^2) = \frac{1}{\sqrt{\det(\mathbf{\sigma})}}.
	\end{equation}
	\begin{figure}[t]
		\includegraphics[width=4cm]{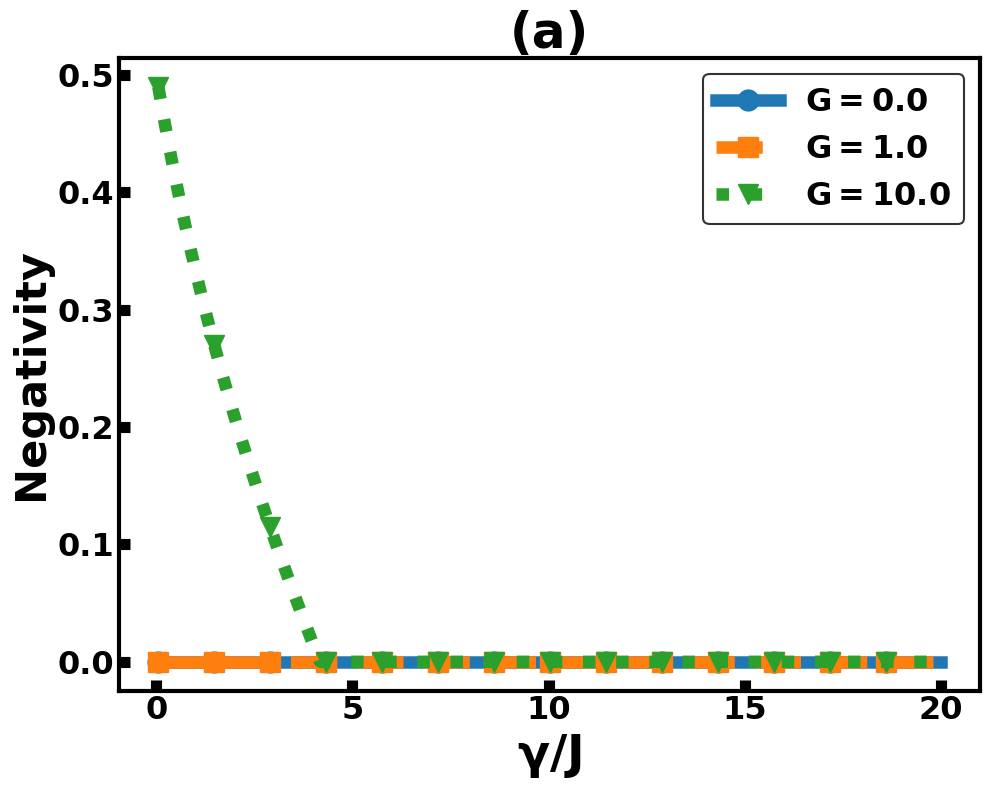}\hspace{0.1cm}\includegraphics[width=4cm]{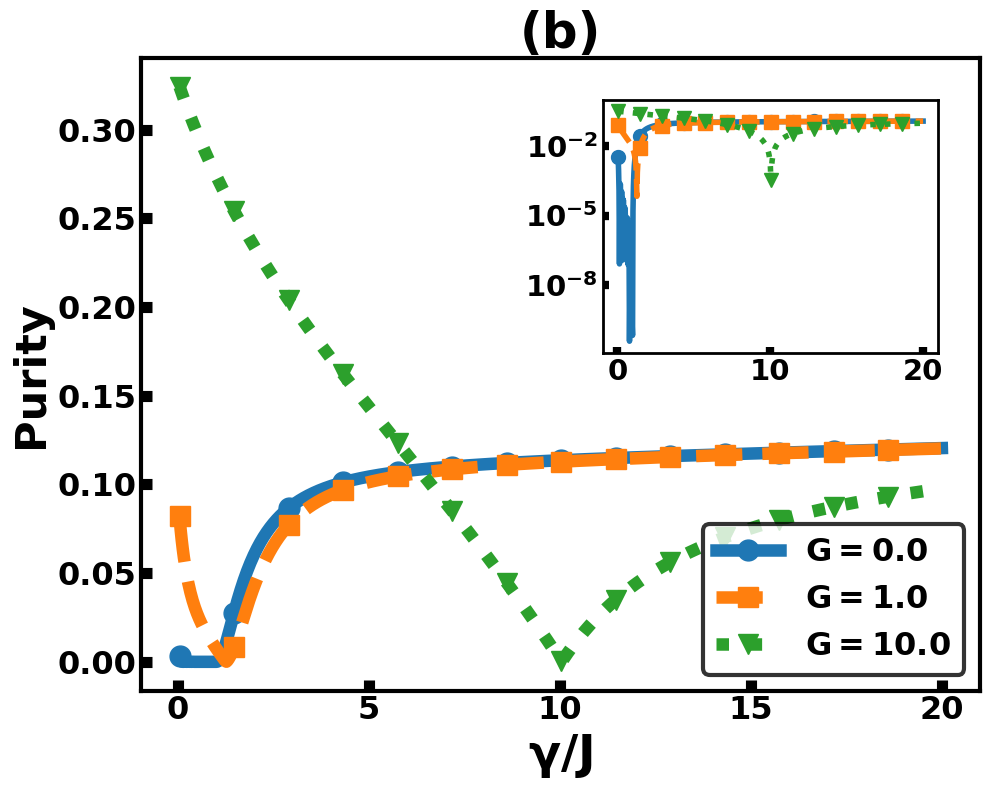}
		\caption{(a) Entanglement negativity as a function of the normalized dissipation $\gamma/J$ for different parametric drive strengths $G$. For weak driving ($G \le 1$), the negativity remains zero, indicating a separable steady state. At stronger driving ($G >1 $), finite entanglement emerges in the weak-dissipation regime but undergoes entanglement sudden death as the dissipation increases. (b) Purity  versus $\gamma/J$. The purity exhibits a pronounced minimum near the exceptional point ($\gamma/J \approx 1$) for undriven case ($G=0$). From the inset of (b), it is clear that the purity is not zero but very small, reflecting maximal mixedness due to the coalescence of eigenmodes and enhanced sensitivity to fluctuations.}
		\label{fig:entanglement}
	\end{figure}	
	In Fig.~(\ref{fig:entanglement}a), we plot intermode entanglement given by Negativity $\mathcal{N}$ for different drive strengths $G$. 		
	We observe that a threshold for the emergence of quantum correlations is observed, indicating that entanglement strongly depends on the magnitude of the parametric drive $G$. For weak driving ($G \le 1$), the negativity remains zero over the entire range of the dissipation-to-coupling ratio $\gamma/J$, indicating that the drive is insufficient to generate bipartite entanglement. When the drive strength is increased (e.g., $G > 1$), finite steady-state entanglement appears in the weak-dissipation regime  because the two-photon drive in cavity $A$ generates local squeezing that is subsequently transferred to cavity $B$ via coherent tunneling $J$. However, as $\gamma/J$ increases, the negativity decreases monotonically and eventually vanishes at a finite dissipation rate. This behavior corresponds to entanglement sudden death \cite{almeida2007environment,chakraborty2019delayed}, where quantum correlations disappear abruptly rather than decaying gradually. The location of this transition depends on the drive strength, larger values of $G$ allow the system to sustain entanglement over a broader range of $\gamma/J$ before it is destroyed by dissipation.

	The purity provides complementary information about the fluctuation properties of the steady state. Fig.~(\ref{fig:entanglement}b) shows the steady-state purity $\mathscr{P}$, which characterizes the global mixedness of the Gaussian state. The purity exhibits a non-monotonic dependence on $\gamma/J$, with a distinct minimum that marks the crossover between coherent dynamics and dissipative effects. 
	In the absence of the parametric drive $G=0$, the purity exhibits a pronounced minimum in the vicinity of the $\mathcal{PT}$-symmetry transition. In this regime, the competition between coherent inter-cavity tunneling and balanced gain--loss processes enhances the influence of dissipative fluctuations, resulting in the strongest mixing of the steady state. Although the gain and loss processes compensate each other on average, the associated quantum fluctuations remain finite and continuously randomize the system's long-time dynamics. Consequently, the steady-state density matrix becomes highly mixed, leading to a marked reduction in the purity. This behavior is consistent with previous studies \cite{huber2020emergence} of balanced gain--loss systems, where the steady state in the unbroken $\mathcal{PT}$-symmetric phase approaches a highly mixed state because the average gain and loss cancel while the underlying quantum fluctuations persist and dominate the long-time dynamics. Furthermore, the pronounced suppression in purity in this case arises due to the growth in fluctuations encoded in the correlation matrix. From  Fig.~(\ref{symp}a),  $\det (\sigma)$ grows strongly due to large values of symplectic eigenvalue $\eta_{-}$ as shown in Fig.~(\ref{symp}b). As $\gamma/J$ approaches unity, the strong competition between loss-gain processes and coherent tunneling results in substantial increase in symplectic eigen value and determinant. This results in highly mixed Gaussian state and thus purity exhibits a pronounced minimum indicating that the system does not immediately recover a well-defined quantum state.

	The introduction of a finite parametric drive ($G>0$) establishes coherent two-photon correlations that partially counteract this fluctuation-induced mixing, thereby increasing the purity and shifting the location of its minimum, the structure of the purity curve changes, the broad minimum observed in the undriven case becomes sharper and more localized. This indicates that the drive modifies the non-Hermitian spectral structure and partially stabilizes the quantum state against dissipative mixing.
	
	Importantly, entanglement vanishes at smaller values of \(\gamma/J\) than the location of the purity minimum, highlighting the distinction between nonlocal quantum correlations and overall mixedness. While inter-cavity correlations are suppressed first, fluctuations continue to grow, leaving the system highly mixed even after entanglement has disappeared. Thus, the purity minimum reflects the buildup of fluctuation-induced mixedness rather than solely the presence of non-Hermitian spectral criticality.
	\begin{figure}[t]
		\includegraphics[width=4cm,height=4cm]{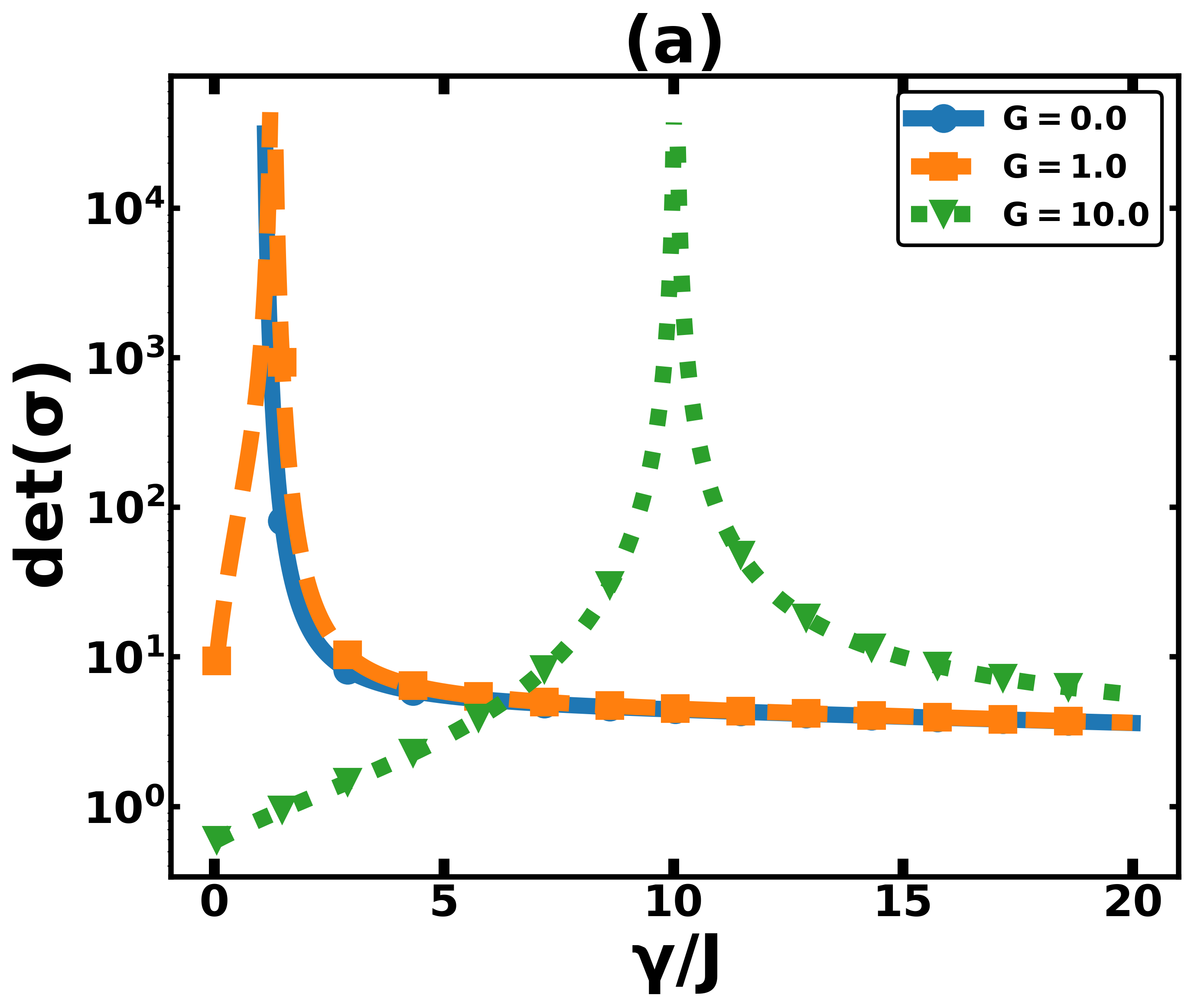}\hspace{0.1cm}\includegraphics[width=4cm,height=4cm]{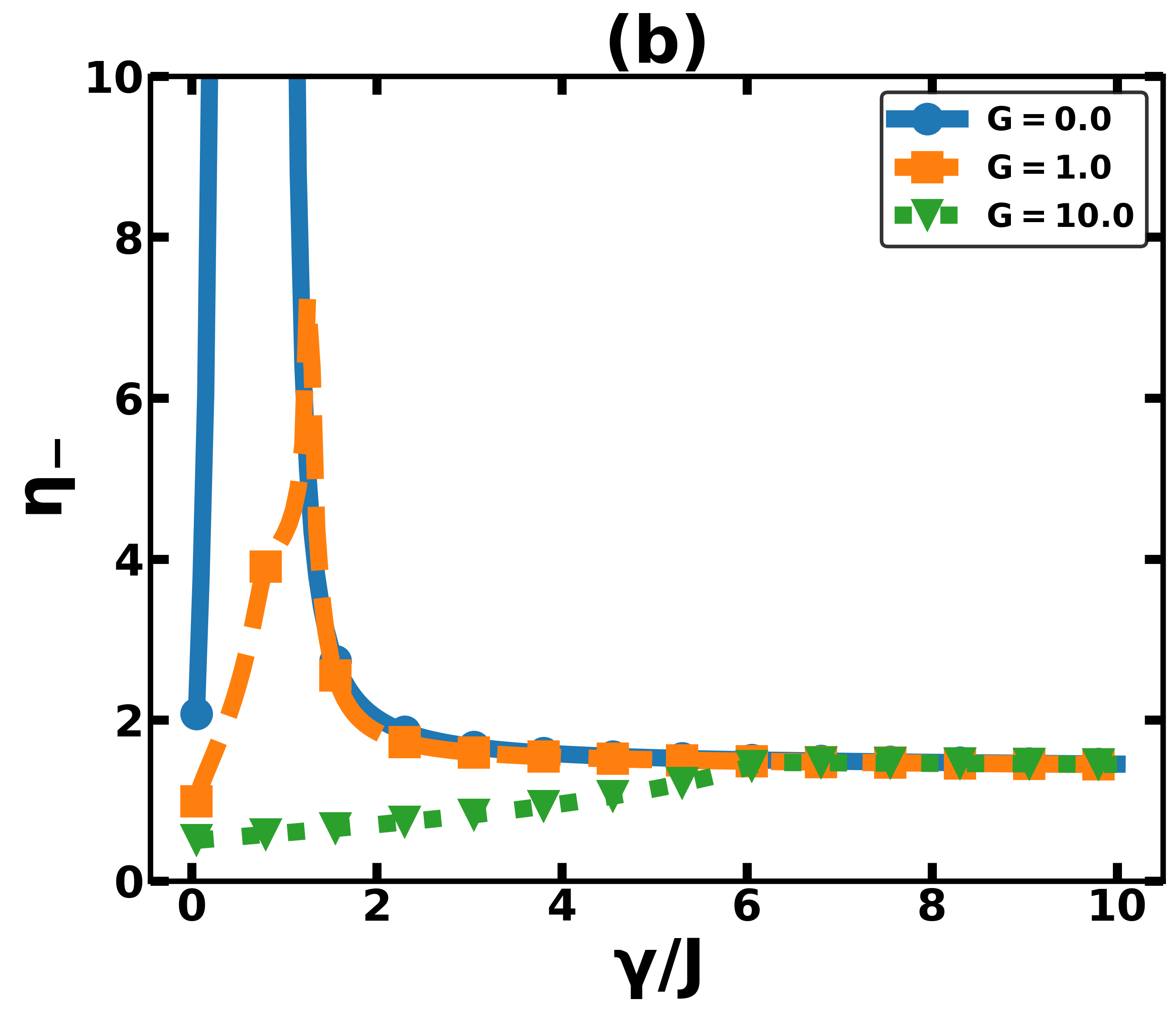}
		\caption{(a)  Determinant of the covariance matrix $\sigma$ versus $\gamma/J$ for varying coupling strengths G. While the $G = 0$ case exhibits a singular divergence, non-zero coupling ($G = 1.0, 10.0$) smooths the response and shifts the peak position, indicating a stabilization of the system’s fluctuations. (b) Evolution of the symplectic eigenvalue $\eta_{-}$ across the dissipation-to-coupling ratio $\gamma/J$. The $G=0$ curve shows a singular peak, identifying a regime of maximum mixedness and minimum purity. For non-zero coupling ($G \neq 0$), the interaction mediates the dissipation, resulting in smoother, non-divergent peaks.}
		\label{symp}
	\end{figure}

\section{Conclusions}
\label{CON}
In this work, we investigated the steady-state properties of a parametrically driven gain–loss cavity dimer using the Schwinger–Keldysh functional formalism. Owing to the quadratic nature of the model, the steady-state covariance matrix and associated quantum correlations can be obtained exactly, allowing a detailed characterization of the interplay between coherent tunneling, balanced gain and loss, and two-photon parametric driving.

 We show that the finite drive fundamentally change the non-Hermitian spectrum by completely removing EP degeneracy of the undriven cavity dimer. As a result, the system is no longer characterized by a conventional $\mathcal{PT}$-symmetry-breaking transition but instead exhibits a smooth crossover between distinct non-equilibrium steady-state regimes governed by the interplay among coherent tunneling, gain--loss processes, parametric amplification, and quantum fluctuations. Furthermore, it is shown that the parametric drive $G$ serves as an effective control parameter that induces a population imbalance between the two cavities and promotes photon localization in the driven cavity. As the gain--loss rate increases, coherent photon redistribution is progressively suppressed, leading to a Zeno-like localization regime, whereas the cooperative action of parametric amplification and coherent tunneling enhances photon redistribution, giving rise to an anti-Zeno-like regime.
	 
We further examined the steady-state quantum correlations through the entanglement Negativity and the purity of the Gaussian state. In the absence of parametric driving, gain--loss-induced fluctuations suppress inter-cavity quantum correlations, resulting in a separable steady state despite coherent tunneling. For finite driving, the two-photon squeezing interaction generates correlated photon pairs that are distributed between the cavities through coherent tunneling, producing finite steady-state entanglement at weak dissipation. Increasing the gain--loss rate progressively enhances local fluctuations, leading to entanglement sudden death and a highly mixed steady state. The purity provides complementary insight into the fluctuation properties of the system, demonstrating that finite parametric driving regularizes the covariance matrix, maintains finite steady-state fluctuations, and modifies the mixedness of the Gaussian state. Together, these results show that the degradation of nonlocal quantum correlations and the buildup of mixedness are governed by distinct aspects of the driven-dissipative dynamics.

Overall, our results demonstrate that two-photon parametric driving provides a versatile mechanism for controlling the spectral, fluctuation, and correlation properties of non-Hermitian cavity dimers. 
Notably, exact solutions for two-photon-driven dissipative bosonic models with interactions have recently been obtained in the many-body setting~\cite{roberts2023competition}, revealing dissipative phase transitions and mode-competition phenomena; extending our Keldysh framework to incorporate such interaction terms is a natural direction for future work.

\section*{Acknowledgment}
We acknowledge fruitful discussions with Dr. Javid A. Naikoo at Palacký University Olomouc. The author FF gratefully acknowledges the financial support from the Council of Scientific and Industrial Research (CSIR) and  University Grants Commission (UGC), India, under the CSIR-UGC-NET-JRF scheme (Beneficiary No.: BJKBR00300999 U ).

\appendix

\section{Derivation of the effective decay rate (Eq. 16)}
	
	The survival probability is defined as $P(t) = |G^R_{a(b)}(t)|^2$. 
	Taking the time derivative using the product rule:
	
	\begin{eqnarray}
		\frac{dP}{dt} = \frac{d[G^R(t)]^*}{dt}G^R(t) + [G^R(t)]^*\frac{dG^R(t)}{dt}
	\end{eqnarray}
	
	Since $G^R(t) = -i\theta(t)e^{-iHt}$, at $t=0$ we have 
	$G^R(0) = -i$, and therefore:
	
	\begin{eqnarray}
		\left.\frac{dP}{dt}\right|_{t=0} = -i\left.\frac{d[G^R(t)]^*}{dt}\right|_{t=0} 
		+ i\left.\frac{dG^R(t)}{dt}\right|_{t=0}
	\end{eqnarray}
	
	Since $\frac{dG^R(t)}{dt}$ is complex, writing it as $X + iY$, 
	the above expression reduces to twice its imaginary part:
	
	\begin{eqnarray}
		\left.\frac{dP}{dt}\right|_{t=0} =-2Y= -2\,\text{Im}\left[\left.\frac{dG^R(t)}{dt}\right|_{t=0}\right]
	\end{eqnarray}
	
	Now using the Fourier transform $G^R(t) = \int_{-\infty}^{\infty}\frac{d\omega}{2\pi}\,e^{-i\omega t}\,G^R(\omega)$, 
	and differentiating with respect to time and setting $t=0$:
	
	\begin{eqnarray}
		\left.\frac{dG^R(t)}{dt}\right|_{t=0} = \int_{-\infty}^{\infty}\frac{d\omega}{2\pi}\,(-i\omega)\,G^R(\omega)
	\end{eqnarray}
	
	Substituting back:
	
	\begin{eqnarray}
		\left.\frac{dP}{dt}\right|_{t=0} 
		= 2\,\text{Im}\left[\int_{-\infty}^{\infty}\frac{d\omega}{2\pi}\,\omega\, G^R(\omega)\right]
	\end{eqnarray}
	Therefore the effective decay rate $\Gamma_{\text{eff}} = -dP/dt|_{t=0}$ is:
	
	\begin{eqnarray}
		\Gamma^{a(b)}_{\text{eff}} = 
		-2\,\text{Im}\left[\int_{-\infty}^{\infty}\frac{d\omega}{2\pi}\,\omega\, 
		G^R_{a(b)}(\omega)\right]
	\end{eqnarray}
	
	which is Eq.~(16) of the main text. As a consistency check of this formula, we consider a single bosonic mode that decays at a rate $\gamma$, with effective Hamiltonian as $ H_{eff}=\omega -i\gamma$. In this case, $G^R(\omega)=\frac{i}{\omega-i\gamma}$, evaluating the frequency integral via residues gives
	\begin{eqnarray}
		\text{Im}\int_{-\infty}^{\infty}\frac{d\omega}{2\pi}\,\omega\, 
		G^R_{a(b)}(\omega)=-\gamma
	\end{eqnarray} 
	which results in $P(t)=1-2\gamma t+ O(t^2) \approx e^{-2\gamma t}$, recovering the expected exponential decay .

\section{Effective description of single cavities}
To isolate the dynamics of the individual cavities and evaluate their respective observables, we perform a Gaussian integration to Eq.~(\ref{action}) over the subsystem degrees of freedom to obtain the effective action for both the $a$-type and $b$-type fields. By integrating out the complementary variables, the effective action for the $a$-type field (cavity $A$) is expressed as:
\begin{widetext}
	\begin{equation}
		S_{eff}^a=\int d\omega \begin{pmatrix}
			a^*_c(\omega)&
			a_c(-\omega)&
			a^*_q(\omega)&
			a_q(-\omega)\end{pmatrix}
		\begin{pmatrix}
			0&D^A_a\\
			D^R_a&D^k_a
		\end{pmatrix}\begin{pmatrix}
			a_c(\omega)\\
			a_c^*(-\omega)\\
			a_q(\omega)\\
			a^*_q(-\omega)\end{pmatrix}
	\end{equation}
\end{widetext}
Here, the inverse retarded Green's function, which dictates the linear causal dynamics of the driven $a$-type field, is given by:
\begin{equation}\footnotesize
	D^R_a=\begin{pmatrix}
		\omega-\omega_0-i\gamma-\Sigma_a(\omega)&-G\\
		-G&-\omega-\omega_0+i\gamma-[\Sigma_a(-\omega)]^*
	\end{pmatrix}
\end{equation}
In this expression, $\Sigma_a(\omega)=\frac{J^2}{\omega-\omega_0+i\gamma}$ represents the self-energy of the $a$-type field, mathematically encapsulating the effective back-action introduced by its coherent coupling to the lossy cavity $B$. Furthermore, the inverse Keldysh component—which captures the quantum fluctuations and dissipation inherent to the balanced gain mechanism—is obtained as:
\begin{equation}
	D_a^K=\begin{pmatrix}
		2i\gamma+\frac{2i\gamma J^2}{(\omega-\omega_0)^2+\gamma^2}&0\\
		0&2i\gamma+\frac{2i\gamma J^2}{(\omega+\omega_0)^2+\gamma^2}
	\end{pmatrix}
\end{equation}
Following a similar procedure for the $b$-type field (cavity $B$), we derive its corresponding inverse retarded Green's function:

\begin{equation}\footnotesize
	D^R_b=\begin{pmatrix}
		\omega-\omega_0+i\gamma-\Sigma_b(\omega)&\frac{GJ^2}{(\omega-i\gamma)^2-\omega_0^2+G^2}\\ \frac{GJ^2}{(\omega-i\gamma)^2-\omega_0^2+G^2}&-\omega-\omega_0-i\gamma-[\Sigma_b(-\omega)]^*
		
	\end{pmatrix}
\end{equation}
where the self-energy for the $b$-type field is defined as $\Sigma_b(\omega)=\frac{J^2(\omega+\omega_0-i\gamma)}{(\omega-i\gamma)^2-\omega_0^2+G^2}$. Notably, the presence of the parametric drive $G$ explicitly alters the off-diagonal components and the effective resonance of cavity $B$ due to the continuous photon exchange between the modes. Finally, the inverse Keldysh component for the $b$-type field, which reflects the complex interplay between the local environmental loss and the non-local drive, is derived as:
\begin{widetext}
	\begin{equation}
		D^K_b=\begin{pmatrix}
			2i\gamma+2i\gamma J^2\frac{(\omega+\omega_0^2)+\gamma^2+G^2}{(\omega^2-\omega_0^2-\gamma^2+G^2)^2+4\gamma^2\omega^2}&\frac{4i\gamma GJ^2(i\gamma-\omega_0)}{(\omega^2-\omega_0^2-\gamma^2+G^2)^2+4\gamma^2\omega^2}\\
			\frac{4i\gamma GJ^2(-i\gamma-\omega_0)}{(\omega^2-\omega_0^2-\gamma^2+G^2)^2+4\gamma^2\omega^2}&2i\gamma+2i\gamma J^2\frac{(\omega-\omega_0^2)+\gamma^2+G^2}{(\omega^2-\omega_0^2-\gamma^2+G^2)^2+4\gamma^2\omega^2}
		\end{pmatrix}
	\end{equation}
\end{widetext}
The steady-state observables for the individual cavities, specifically the photon number densities $\langle N_{a} \rangle$ and $\langle N_{b} \rangle$, are extracted from the Keldysh Green's function $G^{K}(\omega)$ as $2 \langle N_{a(b)} \rangle+1= \int_{-\infty}^{+\infty} \frac{d\omega}{2\pi}iG^K_{a(b)}(\omega)$. Where the Keldysh Green's function is computed via the relation $G^K_{a(b)}=-G^R_{a(b)} D^K_{a(b)} G^A_{a(b)}$.
\section{Covariance matrix}	
The $4 \times 4$ covariance matrix $\sigma$ for our system is defined as:
\begin{equation}
	\sigma = \begin{pmatrix} X & C \\ C^T & Y \end{pmatrix}
\end{equation}		
where, 
\begin{equation}
	\!\!\!\!\!\!	X=\begin{pmatrix}
		\sigma_{11}&\sigma_{12}\\
		\sigma_{21}&\sigma_{22} 
	\end{pmatrix} ;
	\!\!\!	\quad 	Y=\begin{pmatrix}
		\sigma_{33}&\sigma_{34}\\
		\sigma_{43}&\sigma_{44}
	\end{pmatrix}; 
	\!\!\!	 \quad 	C=\begin{pmatrix}
		\sigma_{13}&\sigma_{14}\\
		\sigma_{23}&\sigma_{24} 
		
	\end{pmatrix} 
\end{equation}
Given the quadratures \ref{quadrature},\ref{quadrature2}, the elements $\sigma_{ij}$ have the following form:
\begin{equation}
	\sigma_{11} = \frac{1}{2} \left( \langle aa \rangle + \langle a^{\dagger } a^{\dagger } \rangle + 2\langle a^\dagger a \rangle + 1 \right) 
\end{equation}
\begin{equation}
	\sigma_{22} = -\frac{1}{2} \left( \langle aa \rangle + \langle a^{\dagger }a^{\dagger } \rangle - 2\langle a^\dagger a \rangle - 1 \right) \\
\end{equation}
\begin{equation}
	\sigma_{12} = \sigma_{21} = \frac{1}{2i} \left( \langle aa \rangle - \langle a^{\dagger }a^{\dagger } \rangle \right)
\end{equation}	
\begin{equation}
	\sigma_{33} = \frac{1}{2} \left( \langle bb \rangle + \langle b^{\dagger }b^{\dagger } \rangle + 2\langle b^\dagger b \rangle + 1 \right) 
\end{equation}
\begin{equation}
	\sigma_{44} = -\frac{1}{2} \left( \langle bb \rangle + \langle b^{\dagger }b^{\dagger } \rangle - 2\langle b^\dagger b \rangle - 1 \right) 
\end{equation}
\begin{equation}
	\sigma_{34} = \sigma_{43} = \frac{1}{2i} \left( \langle bb \rangle - \langle b^{\dagger }b^{\dagger } \rangle \right)
\end{equation}
\begin{equation}
	\sigma_{13} = \sigma_{31} = \frac{1}{2} \left( \langle ab \rangle + \langle a^\dagger b^\dagger \rangle + \langle a^\dagger b \rangle + \langle ab^\dagger \rangle \right) 
\end{equation}
\begin{equation}
	\sigma_{24} = \sigma_{42} = -\frac{1}{2} \left( \langle ab \rangle + \langle a^\dagger b^\dagger \rangle - \langle a^\dagger b \rangle - \langle ab^\dagger \rangle \right) 
\end{equation}
\begin{equation}
	\sigma_{14} = \sigma_{41} = \frac{1}{2i} \left( \langle ab \rangle - \langle a^\dagger b^\dagger \rangle + \langle a^\dagger b \rangle - \langle ab^\dagger \rangle \right) 
\end{equation}
\begin{equation}
	\sigma_{23} = \sigma_{32} = \frac{1}{2i} \left( \langle ab \rangle - \langle a^\dagger b^\dagger \rangle - \langle a^\dagger b \rangle + \langle ab^\dagger \rangle \right)
\end{equation}

These correlations are extracted from the elements of the Keldysh Green's function matrix $G^K(\omega)$ Eq.~(\ref{k-com}), where the local photon numbers $\langle a^\dagger a \rangle$ and $\langle b^\dagger b \rangle$ are determined by the diagonal Keldysh components, representing the populations governed by the balanced gain and loss $\gamma$:
\begin{equation}
	\langle a^\dagger a \rangle = \frac{1}{2} \int \frac{d\omega}{2\pi} i G_{aa}^K(\omega) - \frac{1}{2},
\end{equation}
\begin{equation}
	\langle b^\dagger b \rangle = \frac{1}{2} \int \frac{d\omega}{2\pi} i G_{bb}^K(\omega) - \frac{1}{2}.
\end{equation}
The anomalous correlations $\langle aa \rangle$ and $\langle bb \rangle$ arise from the off-diagonal Nambu terms, directly reflecting the squeezing generated by the two-photon parametric drive $G$ in cavity $A$:
\begin{equation}
	\langle aa \rangle =  \int \frac{d\omega}{2\pi} i G_{aa}^K(\omega),
\end{equation}

\begin{equation}
	\langle bb \rangle =  \int \frac{d\omega}{2\pi} i G_{bb}^K(\omega).
\end{equation}
Furthermore, the inter-cavity correlations $\langle ab \rangle$, $\langle a^\dagger b^\dagger \rangle$, $\langle a^\dagger b \rangle$ and $\langle a b^\dagger \rangle$ are derived from the cross-cavity blocks of $G^K(\omega)$, quantifying the coherent exchange and inter-mode entanglement mediated by the tunneling $J$:
\begin{equation}
	\langle ab \rangle =  \int \frac{d\omega}{2\pi} i G_{ab}^K(\omega).
\end{equation}

Once these integrated expectation values are injected into the elements $\sigma_{ij}$, the steady-state non-classical properties of the dimer are evaluated. The entanglement negativity $\mathcal{N}$ is calculated from the smallest symplectic eigenvalue $\eta_-$ of the partially transposed covariance matrix, while the global mixedness of the Gaussian state is determined by the purity $\mathscr{P} = 1/\sqrt{\det\sigma}$.

\bibliography{refer}
\end{document}